\PassOptionsToPackage{table}{xcolor}
\documentclass[acmsmall]{acmart}

\ifPDFTeX\usepackage[T1]{fontenc}\fi
\usepackage{microtype}
\usepackage{textcomp}
\usepackage{soul}
\usepackage{comment}
\usepackage[normalem]{ulem}

\usepackage{amsmath}
\usepackage{amsthm}

\usepackage{graphicx}
\usepackage[table]{xcolor}
\usepackage{colortbl}
\usepackage{adjustbox}
\usepackage{float}
\usepackage{subcaption}     %
\usepackage[most]{tcolorbox}
\usepackage{orcidlink}
\usepackage{pifont}

\usepackage{booktabs}
\usepackage{multirow}
\usepackage{tabularx}
\usepackage{tablefootnote}
\usepackage{stfloats}

\usepackage{enumitem}

\usepackage{listings}
\usepackage{xcolor}
\usepackage{enumitem}
\hypersetup{hidelinks}
\usepackage[linesnumbered,ruled,vlined]{algorithm2e}

\usepackage{multicol}

\usepackage{tikz}
\usepackage{pgfplots}
\usepackage{pgfplotstable}
\pgfplotsset{compat=1.18}
\usepgfplotslibrary{groupplots}
\definecolor{colorSchemI}{RGB}{10,50,188}
\definecolor{colorGMM}{RGB}{160,48,64}
\definecolor{colorELSH}{RGB}{255,165,0}
\definecolor{colorAllInOne}{RGB}{90,90,90}
\definecolor{colorLabelOnly}{RGB}{220,20,60}
\definecolor{colorPropOnly}{RGB}{170,0,255}
\definecolor{colorHDBSCAN}{RGB}{0,170,170}
\definecolor{colorKMeans}{RGB}{0,130,0}
\definecolor{colorLLM}{HTML}{E65AA7}
\pgfplotsset{
  styleELSH/.style={color=colorELSH,thick,mark=x,mark size=2pt},
  styleGMM/.style={color=colorGMM,thick,mark=square,mark size=1.6pt},
  styleSchemI/.style={color=colorSchemI,thick,mark=pentagon,mark size=2pt},
  styleAllInOne/.style={color=colorAllInOne,thick,dashed,mark=diamond*,mark size=2pt},
  styleLabelOnly/.style={color=colorLabelOnly,thick,mark=star,mark size=2pt},
  stylePropOnly/.style={color=colorPropOnly,thick,dotted,mark=*,mark size=1.5pt},
  styleHDBSCAN/.style={color=colorHDBSCAN,thick,dashdotted,mark=triangle,mark size=2pt},
  styleKMeans/.style={color=colorKMeans,thick,loosely dashed,mark=+,mark size=2pt},
  styleLLM/.style={color=colorLLM,thick,densely dashed,mark=diamond*,mark size=1.8pt}
}

\usetikzlibrary{arrows.meta, positioning, shapes.geometric, shapes.misc,
                shapes.multipart, fit, calc}
\DeclareRobustCommand{\pgsbclock}{%
  \tikz[baseline=-0.55ex, line width=0.35pt] {%
    \draw (0,0) circle (0.8ex);
    \draw (0,0.52ex) -- (0,0) -- (0.4ex,-0.25ex);
  }%
}

\tikzset{
  hive/.style={
    circle, draw, fill=gray!20, minimum size=1cm, align=center, font=\scriptsize
  }
}

\definecolor{hiveBlue}{HTML}{A7C7E7}
\definecolor{hiveOrange}{HTML}{F9D3B4}
\definecolor{hiveRed}{HTML}{F4B6C2}
\definecolor{hiveGreen}{HTML}{C5E8C8}

\tikzset{
  hiveperson/.style={hive, draw=hiveBlue,   line width=1.2pt, fill=none},
  hiveorg/.style   ={hive, draw=hiveOrange, line width=1.2pt, fill=none},
  hivepost/.style  ={hive, draw=hiveRed,    line width=1.2pt, fill=none},
  hiveplace/.style ={hive, draw=hiveGreen,  line width=1.2pt, fill=none}
}

\makeatletter
\newcommand{\examplebox}[1]{%
  \begin{tcolorbox}[
    breakable,
    colback=gray!5!white,
    boxrule=0pt,
    colframe=white,
    left=0mm, right=0mm, top=0.0mm, bottom=0.0mm,
    before skip=1pt plus 1pt, after skip=1pt plus 1pt
  ]
    {\small
     \def\thm@space@setup{\thm@preskip=1pt \thm@postskip=1pt}%
     #1}%
  \end{tcolorbox}%
}
\makeatother

\definecolor{frstgreen}{RGB}{34,139,34}
\definecolor{orng}{RGB}{255,140,0}
\definecolor{linkblue}{RGB}{0,102,204}
\newcommand{\myref}[2]{\hyperref[#2]{\textcolor{linkblue}{#1~\ref*{#2}}}}
\newcommand{\appendixlink}[1]{\hyperref[app:apendix]{#1}}

\newcommand{\appendixautoref}[1]{\autoref{#1}}

\newcommand{\mpara}[1]{\noindent{\bf #1}}

\theoremstyle{definition}
\newtheorem{definition}{Definition}[section]
\newtheorem{exmp}{Example}

\makeatletter
\def\th@definition{%
  \normalfont
  \setlength\parindent{0pt}
  \setlength\parskip{0pt}
}
\makeatother

\newcounter{takeawaycounter}
\renewcommand{\thetakeawaycounter}{\arabic{takeawaycounter}}

\tcbset{
  takeawaystyle/.style={
    colback=gray!10,
    colframe=black!70,
    fonttitle=\bfseries,
    boxrule=0.8pt,
    arc=2pt,
    left=4pt, right=4pt, top=4pt, bottom=4pt
  }
}

\lstdefinelanguage{XML}{
  morekeywords={xs:schema, xs:element, xs:complexType, xs:sequence,
                xs:attribute, xs:annotation, xs:appinfo},
  sensitive=true,
  morecomment=[s]{<!--}{-->},
  morestring=[b]",
}

\lstdefinestyle{myxmlstyle}{
  language=XML,
  basicstyle=\scriptsize\ttfamily,
  backgroundcolor=\color{gray!5},
  showspaces=false,
  showstringspaces=false,
  showtabs=false,
  frame=single,
  captionpos=b,
  breaklines=true,
  breakatwhitespace=true,
  tabsize=1
}

\AtBeginDocument{%
}

\newcommand{\oraclename}{K-Means (oracle-$k$)}

\makeatletter
\g@addto@macro\@titlefont{\fontsize{14.5bp}{18pt}\selectfont%
  \rightskip=0pt plus .3\linewidth\parfillskip=0pt plus .3\linewidth}
\makeatother

\begin{document}
\setcopyright{cc}
\setcctype{by}
\acmJournal{PACMMOD}
\acmYear{2027} \acmVolume{5} \acmNumber{1 (SIGMOD)} \acmArticle{45}
\acmMonth{2} \acmDOI{10.1145/3875397}
\copyrightyear{2027}

\received{17 July 2026}
\received[revised]{19 November 2026}
\received[accepted]{12 December 2026}

\title{PG-SB: Benchmarking Schema Discovery for Property Graphs}

\author{Sophia Sideri}
\orcid{0009-0000-7100-0452}
\affiliation{%
  \institution{LIPADE, Universit\'e Paris Cit\'e}
  \city{Paris}
  \country{France}
}
\affiliation{%
  \institution{CSD, University of Crete}
  \city{Heraklion}
  \country{Greece}
}
\email{sophisid@csd.uoc.gr}

\author{Georgia Troullinou}
\orcid{0000-0001-8033-7372}
\affiliation{%
  \institution{Institute of Computer Science, FORTH}
  \city{Heraklion}
  \country{Greece}
}
\email{troulin@ics.forth.gr}

\author{Elisjana Ymeralli}
\orcid{0009-0009-2748-9815}
\affiliation{%
  \institution{Institute of Computer Science, FORTH}
  \city{Heraklion}
  \country{Greece}
}
\email{ymeralli@ics.forth.gr}

\author{Vasilis Efthymiou}
\orcid{0000-0002-0683-030X}
\affiliation{%
  \institution{Harokopio University of Athens}
  \city{Athens}
  \country{Greece}
}
\email{vefthym@hua.gr}

\author{Themis Palpanas}
\orcid{0000-0002-8031-0265}
\affiliation{
  \institution{LIPADE, Universit\'e Paris Cit\'e}
  \city{Paris}
  \country{France}
}
\email{themis@mi.parisdescartes.fr}

\author{Dimitris Plexousakis}
\orcid{0000-0002-0863-8266}
\affiliation{%
  \institution{CSD, University of Crete}
  \city{Heraklion}
  \country{Greece}
}
\affiliation{%
  \institution{Institute of Computer Science, FORTH}
  \city{Heraklion}
  \country{Greece}
}
\email{dp@ics.forth.gr}

\author{Haridimos Kondylakis}
\orcid{0000-0002-9917-4486}
\affiliation{%
  \institution{CSD, University of Crete}
  \city{Heraklion}
  \country{Greece}
}
\affiliation{%
  \institution{Institute of Computer Science, FORTH}
  \city{Heraklion}
  \country{Greece}
}
\email{kondylak@ics.forth.gr}
\renewcommand{\shortauthors}{Sideri et al.}

\begin{abstract}
Property Graphs (PGs) enable flexible and evolving data modeling, but the absence of explicit schemas hinders data management. Despite recent advances, the field lacks a shared evaluation target and a standardized benchmark for reproducible evaluation.  Primarily targeting GQL graph types with key-label-set typing, we introduce PG-SB, a benchmark-oriented specification of the discovery task: a fixed target language, input-relative validity conditions, and an explicit convention that selects one reference among the many valid schemas of a graph. PG-SB unifies ten heterogeneous real and synthetic datasets with systematically constructed reference schemas, a configurable perturbation framework, and a multi-metric evaluation suite, enabling controlled stress-testing across nine structural and semantic choke points. Our study reveals that no method is universally best: label-driven approaches excel on clean, fully labeled graphs but degrade sharply under missing labels and synonymy, whereas structure-aware methods remain more robust yet underperform on edge-type inference. Moreover, high F1 scores can coexist with inaccurate schemas, underlining the need for schema-level metrics. By relating failures to the conditions that cause them, PG-SB helps explain why methods fail and establishes a reproducible foundation for systematic progress in PG schema discovery.
\end{abstract}

\ccsdesc[500]{Information systems~Graph-based database models}
\ccsdesc[300]{Information systems~Database performance evaluation}
\keywords{Property graphs, schema discovery, benchmarking, graph query language}
\maketitle

\section{Introduction}
\label{sec:intro}
Schema discovery is the process of automatically inferring the structural organization of data, either in the absence of an explicit schema or by refining incomplete, implicit, or partially specified schema information~\cite{miller2003schema,kondylakis2009ontology}. This includes not only identifying schema-level types and their structural characteristics, but also assigning each data instance to the inferred entity type it instantiates.
Schema plays a central role in modern data management, supporting integration of heterogeneous sources~\cite{DBLP:conf/caise/KondylakisETYP24,ameryahia2026datagems}, query optimization~\cite{lee2026turbolynx,dumbrava2019approximate,mulder2025optimizing}, exploration~\cite{lissandrini2018x2q,polleres2023does}, and data quality assurance~\cite{bonifati2019schema}. 
While extensively studied for relational~\cite{10.14778/2536336.2536343,bogatu2020dataset,khatiwada2025tabsketchfm} and semi-structured data~\cite{dani2024introducing,discala2016automatic,mior2023jsonoid,yun2024recg}, schema discovery in \emph{property graphs} (PGs) introduces several challenges.
PGs are directed multigraphs in which both nodes and edges carry labels and key–value properties~\cite{angles2018property}.
Unlike relational databases, PGs do not require an explicit schema~\cite{DBLP:journals/corr/abs-2411-09999,DBLP:journals/pvldb/BonifatiDMGJLP22}.
They evolve organically as new labels, properties, and relationships are introduced.
This flexibility has enabled their adoption across many domains
such as social networks, bioinformatics, finance, and telecommunications~\cite{katal2013big,sahu2020ubiquity, mione2025property,cambria2026data}.
However, the absence of an enforced schema complicates data management~\cite{lissandrini2022knowledge}.
Over time, labels may be inconsistently applied or semantically ambiguous, properties may become sparse or noisy, and structural constraints remain implicit, compromising data usability and maintainability.

Schema discovery aims to produce a schema abstraction from instance-level data, 
that an enforced schema would otherwise provide. It can assist in several applications like integration~\cite{bonifati2024transforming,sideripg2rdf}, validation~\cite{bonifati2019schema,dumbrava2026expressive}, optimization~\cite{sharma2025schema,bebee2026poseidon}, and exploration~\cite{sideri2026pg,athinaiou2019vesel}.
The notion of a PG schema\footnote{We use ``PG schema'' to refer to a property graph schema in general, and ``PG-Schema'' to the specific model~\cite{DBLP:journals/pacmmod/AnglesBD0GHLLMM23}.} itself is well studied: it has been formalized using diverse
abstractions~\cite{DBLP:conf/icde/AlotaibiLQEO21,angles2018property,DBLP:journals/csur/AnglesABHRV17,bonifati2018querying,hartig2014reconciliation,DBLP:conf/grades/HartigH19,rodriguez2010constructions,DBLP:journals/ase/SharmaS22,DBLP:conf/sigmod/AnglesBDFHHLLLM21,beeren2023formal,boudaoud2025relational},
most prominently in PG-Schema~\cite{DBLP:journals/pacmmod/AnglesBD0GHLLMM23},
where a schema consists of node and edge types together with their
labels, properties, and constraints. The schema \emph{discovery}
problem, in contrast, is evaluated under different input, output, and reference conventions across
systems: some works equate types with individual
labels~\cite{DBLP:conf/edbt/BonifatiDM22,DBLP:journals/pvldb/BonifatiDMGJLP22},
others derive types from the co-occurring label--property
signatures~\cite{lbath2021schema}, and still others rely on clustering
structurally similar nodes~\cite{PG-HIVE}. This definitional gap is
compounded by an evaluation gap:
evaluations reported so far focus narrowly on type clustering 
and do not assess the extracted schema as a whole~\cite{DBLP:conf/edbt/BonifatiDM22,DBLP:journals/pvldb/BonifatiDMGJLP22,PG-HIVE,limnaios2026quantum}.

\definecolor{hiveBlue}{HTML}{A7C7E7}    %
\definecolor{examplePost}{HTML}{BFE0B2}
\definecolor{exampleActorPerson}{HTML}{FFD86B}
\definecolor{exampleActorOrg}{HTML}{B9A7DE}
\tikzset{
  pgcircle/.style={
    circle,
    minimum size=1.65cm,
    line width=1.1pt,
    align=center,
    font=\sffamily\bfseries\small
  },
  propset/.style={
    draw=black!35,
    fill=gray!12,
    thick,
    rounded corners=3pt,
    align=left,
    font=\sffamily,
    inner sep=4pt,
    text width=2.6cm
  },
  relLink/.style={
    ->,
    draw=black!60,
    line width=0.9pt
  },
  propLink/.style={
    -,
    draw=black!50,
    line width=0.7pt
  },
  edgelabel/.style={
    font=\sffamily\footnotesize,
    fill=white,
    inner sep=1pt,
    align=center
  }
}
\newcommand{\propside}[4]{%
  \node[propset, #4] (#2) {#3};
  \draw[propLink] (#1) -- (#2);
}

\begin{figure}[!htbp]
\centering
\resizebox{0.65\columnwidth}{!}{%
\begin{tikzpicture}[node distance=1.2cm and 1.6cm]

\node[pgcircle, fill=hiveBlue] (bob) at (0,0) {Human\\ \LARGE $v_b$};

\node[pgcircle, fill=hiveBlue] (alice) at (3.8,1.4) {\LARGE $v_a$};

\node[pgcircle, fill=exampleActorPerson] (john) at (7.6,0) {
  \textcolor{purple}{Actor}\\Person\\ \LARGE $v_j$
};

\node[pgcircle, fill=examplePost] (post1) at (-2.4,-1.9) {
  Post\\\LARGE $v_{p1}$
};

\node[pgcircle, fill=examplePost] (post2) at (10.0,-1.9) {
  Post\\\LARGE $v_{p2}$
};

\node[pgcircle, fill=exampleActorOrg] (org) at (3.8,-1.9) {
  \textcolor{purple}{Actor}\\Org.\\\LARGE $v_{org}$
};

\propside{bob}{bobProps}{
\textbf{name}: Dwight\\
\textbf{bday}: 1/20/1970
}{above=0.4cm of bob}

\propside{alice}{aliceProps}{
\textbf{name}: Pam\\
\textbf{hobby}: art
}{above=0.1cm of alice}

\propside{john}{johnProps}{
\textbf{name}: Jim\\
\textbf{gender}: male\\
\textbf{hobby}: sports
}{above=0.4cm of john}

\propside{post1}{post1Props}{
\textbf{imgFile}: img.png
}{below=0.15cm of post1}

\node[draw=black!35, fill=gray!12, thick, rounded corners=3pt,
  font=\sffamily, inner sep=4pt, below=0.15cm of post2] (post2Props)
  {\textbf{content}: ``Parkour!''};
\draw[propLink] (post2) -- (post2Props);

\propside{org}{orgProps}{
\textbf{name}: The Office
}{below=0.15cm of org, text width=3.3cm}

\draw[relLink] (alice) -- node[edgelabel] {
  \shortstack{KNOWS\\\LARGE $e_1$}
} (john);

\draw[relLink] (alice) -- node[edgelabel] {
  \shortstack{KNOWS\\\textit{since: 2005}\\\LARGE $e_2$}
} (bob);

\draw[relLink] (bob) -- node[edgelabel] {
  \shortstack{LIKES\\\LARGE $e_3$}
} (post1);

\draw[relLink] (john) -- node[edgelabel] {
  \shortstack{LIKES\\\LARGE $e_4$}
} (post2);

\draw[relLink] (alice) -- node[edgelabel] {
  \shortstack{WORKS\_AT\\\LARGE $e_5$}
} (org);

\draw[relLink] (bob) -- node[edgelabel, pos=0.55] {
  \shortstack{WORKS\_AT\\\LARGE $e_6$}
} (org);

\draw[relLink] (john) -- node[edgelabel, pos=0.55] {
  \shortstack{WORKS\_AT\\\LARGE $e_7$}
} (org);
\end{tikzpicture}
}
\caption{Example with synonymy,  missing labels,  multi-label ambiguity, and heterogeneous/sparse properties.}
\label{fig:pg-acm1}
\Description{Six nodes represent three people, two posts and an organization. KNOWS, LIKES and WORKS\_AT connect them. One person has no label and another has both Person and Actor labels.}
\end{figure}
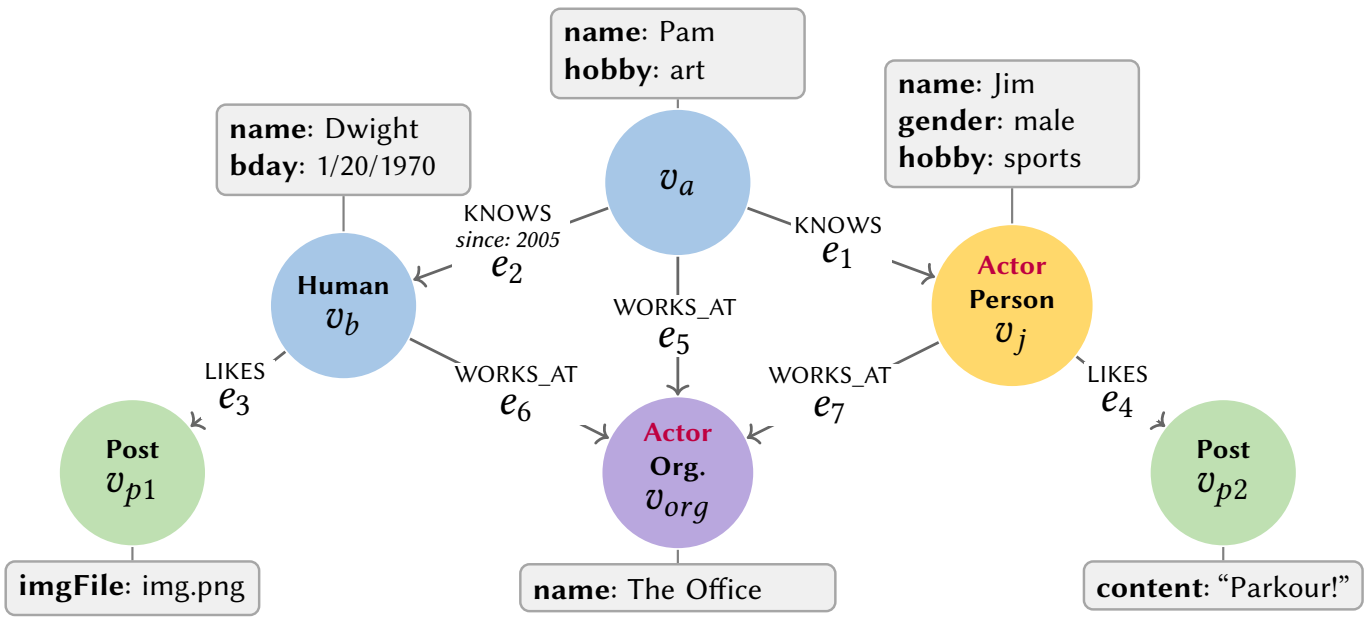
A stable target for discovery only recently emerged (PG-Schema in
2023, and GQL became an ISO in
2024~\cite{iso39075}) and, without a shared problem definition and evaluation methodology, new methods could not demonstrate progress over prior ones. Our work is complementary to both, providing a method-agnostic specification of the discovery problem and a reproducible benchmark to assess any approach against it.
Beyond definitional ambiguity, the PG schema discovery
process is challenged by recurring \emph{structural and semantic choke points} (CPs), i.e., data characteristics that systematically stress inference mechanisms. 
They include (i) structural node heterogeneity, (ii) missing labels, (iii) multi-label annotation, (iv) synonymous labels, (v) node pattern diversity, (vi) structural edge heterogeneity, (vii) graph size, (viii) low density and (ix) low connectivity (\autoref{sec:design}).
These CPs weaken structural and semantic signals, introduce ambiguity, and amplify computational complexity, making schema discovery significantly more challenging.
\examplebox{
\begin{exmp}
\autoref{fig:pg-acm1} illustrates these CPs in a small social-media graph.
First, \emph{synonymy}: node $v_b$ is labeled \texttt{Human} although it represents the same conceptual entity as nodes labeled \texttt{Person}.
Second, \emph{missing labels:} node $v_a$ is unlabeled, yet its properties suggest it should be a person.
Third, \emph{multi-label ambiguity}: node $v_j$ carries \texttt{Person} \& \texttt{Actor} labels, while $v_{org}$ is labeled \texttt{Organization} \& \texttt{Actor}.
Finally, \emph{structural heterogeneity}: instances of the same type do not share identical property sets (e.g., some persons lack \texttt{gender} or \texttt{bday}).
Depending on the modeling assumption, types may be derived from single labels, combinations of labels, property signatures, or 
relationships such as \texttt{KNOWS} \& \texttt{LIKES}.
\end{exmp}
}

\noindent These irregularities raise fundamental questions. 
Should each label (or set of labels) correspond to a distinct type?  
Should types be defined by label sets, property signatures, or structural similarity? 
Different assumptions yield different schema abstractions. 
Without a shared evaluation target and controlled evaluation conditions, results across systems remain difficult to compare.
Controlled evaluation  requires changing the data along each CP, which we do with configurable perturbation parameters called \emph{knobs}.
In this paper, we address these gaps through the following contributions:

\begin{itemize}[noitemsep, topsep=0pt, left=0pt]
  \item \textbf{A benchmark-oriented specification of PG schema discovery.} We primarily target one reference language (GQL  types with key label sets, i.e., nominal typing) and specify the correctness conditions of a valid output
  (Section~\ref{sec:schemadisc}).
  
  \item \textbf{Operationalized choke points.} We identify nine choke points ($CP_1$–$CP_9$), give each one a measurable indicator, and map each perturbation \emph{knob} to the $CP$s it changes.
  \item \textbf{A unified benchmark resource (PG-SB)}. Ten heterogeneous datasets (five real, five synthetic) with 
  reference schemas, several perturbation variants per dataset, assignment-level metrics (micro/macro F1, AMI, ARI), schema-level metrics (schema edit distance, data-type error), efficiency metrics (runtime, peak memory), and reusable scripts, all open released.
  \item \textbf{An empirical study of the state of the art.} We evaluate representative PG schema discovery approaches and baselines, including a new LLM-assisted method, exposing how each method behaves under different cases.
   \item \textbf{Key findings and open directions.} Our evaluation reveals all methods struggle under different conditions: label-based approaches perform well on clean data but degrade when labels are inconsistent, while structure aware methods can be more robust, still they do not achieve reliable performance. High F1 scores can coexist with inaccurate schemas, including missing or incorrect properties, data types, mandatory flags, cardinalities, and that synonymy remains unresolved.
\end{itemize}

\noindent To the best of our knowledge, PG-SB is the first 
 benchmark dedicated to property graph schema discovery that combines an explicit  evaluation target, accompanied by controlled perturbations that are mapped to several stressors that arise in real-world deployments, reproducible artifacts (datasets, reference schemas, knobs, metrics, scripts) in a unified framework.

\section{Related Work}
\label{sec:relatedWork}

Schema discovery has been studied across data models~\cite{kondylakis2025property}, but unlike relational, NoSQL, or RDF~\cite{belefqih2025novel,kardoulakis2021hint}, PGs combine multi-labeled nodes, heterogeneous properties, optional keys, and implicit hierarchies, making schema inference fundamentally under-constrained.

\mpara{Schema discovery beyond PGs.} For relational data, schema discovery is largely framed as table or dataset discovery~\cite{belefqih2025novel,katal2013big,10.14778/2536336.2536343}, where the schema is fixed. 
For semi-structured and JSON data, schema inference generalizes nested key–value records~\cite{dani2024introducing,discala2016automatic,mione2025property,yun2024recg}. For RDF, type discovery proceeds via clustering of subjects by predicate signature~\cite{kardoulakis2021hint}, with formal foundations in grammatical inference of shape expression schemas under typed input graphs~\cite{DBLP:journals/corr/abs-2107-04891}. 
PGs differ from all these:
nodes and edges carry both labels and properties, edge typing depends on endpoint types, and labels have no standard mapping to types. Thus, these approaches do not transfer directly.

\mpara{PG schema models.} PG-Schema~\cite{DBLP:journals/pacmmod/AnglesBD0GHLLMM23} is the most widely adopted PG schema formalization. It defines node/edge types with mandatory/optional properties, data types, cardinalities, and constraints. PG-Keys~\cite{DBLP:conf/sigmod/AnglesBDFHHLLLM21} formalizes key constraints. Earlier formalizations include FLaSC~\cite{DBLP:journals/ase/SharmaS22}, graph schema design frameworks~\cite{DBLP:journals/corr/abs-2411-09999}, GraphQL-based definitions~\cite{DBLP:conf/grades/HartigH19}, and RDF*-PG reconciliation~\cite{hartig2014reconciliation}. Angles et al.~\cite{DBLP:journals/csur/AnglesABHRV17}  distinguish prescriptive from descriptive schemas via graph homomorphisms and rewriting rules. Boudaoud et al.~\cite{boudaoud2025relational} map relational schemas, constraints, and queries onto PGs.

\mpara{PG schema discovery methods.}
SchemI~\cite{lbath2021schema} provides the first end-to-end pipeline: it
serializes the graph 
and applies MapReduce
to derive types from label sets, reporting accuracy against
manually constructed schemas.
GMMSchema~\cite{DBLP:conf/edbt/BonifatiDM22,DBLP:journals/pvldb/BonifatiDMGJLP22}
infers label-driven types and their hierarchies via hierarchical clustering
with Gaussian Mixture Models over label--property co-occurrence, comparing against SchemI.
PG-HIVE~\cite{PG-HIVE} combines LSH with structure-aware clustering to infer
node/edge types, properties, data types, and cardinalities without relying
on labels as a primary signal.
These methods span a label-driven to structure-aware spectrum and report
different metrics on inconsistent dataset selections; no method attributes performance to specific conditions (missing labels, structural noise, poor connectivity, synonymity), since no shared evaluation exists. 
Meanwhile, vendor introspection tools (e.g., Neo4j's apoc.meta) amount to grouping by label set, confirming practical demand while underscoring the naivety of deployed solutions.

\mpara{PG constraint discovery and adjacent tasks.} 
Another line of work targets the discovery of constraints over PGs (e.g., cardinality bounds, dependencies, or path constraints) either as a stand-alone task~\cite{DBLP:journals/csur/AnglesABHRV17,bonifati2019schema} or in the context of schema validation and evolution~\cite{hausler2025model, hausler2026heterogeneity}.  Meta-property graphs{~\cite{nooijen2026meta}}, declarative PG transformations{~\cite{bonifati2024dtgraph}}, and PG-to-RDF conversion{~\cite{sideripg2rdf}} further motivate having a stable, machine-readable schema representation as a foundation for graph data 
pipelines.

\mpara{Evaluation \& Benchmarks.} Public PG datasets are scattered across prior work~\cite{DBLP:conf/edbt/BonifatiDM22,bonifati2024dtgraph,cazzaro2025zograscope,lbath2021schema,10577554,giakatos2025pythia,sideripg2rdf,hausler2025model,cambria2026data,nooijen2026meta,prat2017towards,hu2020open} and typically used in isolation. 
At the same time, LDBC~\cite{boncz2013ldbc,angles2020ldbc,erling2015ldbc,DBLP:journals/pvldb/SzarnyasWSSBWZB22} has established a benchmark of graph data management~\cite{boncz2013tpc,boncz2013ldbc,kotsev2016benchmarking}, mostly to test scalability, but has limited stress points for evaluating the 
perplexity of the PGs (\autoref{sec:insights}). 
Additionally, prior RDF benchmarks introduce coherence to show how consistently properties appear across instances of the same type~\cite{10.1145/1989323.1989340,meimaris2017extended}. PG-SB extends this idea by utilizing both synthetic and real datasets and introducing perturbations to make the datasets less coherent.

Related generators include gMark~\cite{bagan2017gmark}, which produces graphs and workloads from a user-defined schema controlled by tunable knobs, and its property graph counterpart pgMark~\cite{pgmarkSoftware}. PGFuzz~\cite{dumbrava2025pgfuzz} applies coverage-guided, schema-aware transformations to test graph-related tasks.
Similarly, PG-SB applies parameterized, reproducible stress to graph inputs, but it differs in task and the oracle.
gMark and pgMark start from a known schema and generate new instances that fully conform to it, with exactly one type per node. 
PG-SB instead starts from existing graphs whose schema is not given, and removes or alters information in them, preserving native heterogeneity.
PGFuzz applies similar mutations, but chooses each next mutation based on whether the previous one increased code coverage, and checks only whether the application crashes. 
PG-SB instead applies each perturbation once, at a fixed rate set in advance, and compares the output to the reference schema of the original graph, so that a performance drop can be attributed to that perturbation.

\mpara{Limitations of Existing Evaluations.} A coherent evaluation methodology for PG schema discovery would require six elements: (i) a shared specification of the discovery task—its target language, expected output, and correctness conditions; (ii) a constructive ground-truth procedure that can be applied uniformly across datasets; (iii) controlled perturbation of the input graphs so that robustness can be measured rather than guessed; (iv) per-choke-point evaluation function, i.e., the ability to link observed performance changes to specific structural or semantic stressors; (v) a shared metric suite covering effectiveness, efficiency, and schema-level similarity; and (vi) reproducible artifacts.

\section{Schema Discovery for Property Graphs}
\label{sec:schemadisc}
PGs represent data as nodes and edges annotated with labels and 
key–value properties. Nodes represent entities (e.g., people, places), edges represent relationships (e.g., knows, likes), and both may carry multiple labels and properties.  
We use the data model and notation of PG-Schema~\cite{DBLP:journals/pacmmod/AnglesBD0GHLLMM23} to formalize the schema discovery problem by specifying its input, output, and correctness conditions.

\mpara{Target schema language.}
Schema languages for PGs differ in how types are identified.
Under \emph{structural} typing, 
two node types may carry the same labels and differ in any structural feature, e.g., \texttt{(:Person \{name STRING\})} and \texttt{(:Person \{name INT\})}. 
Under \emph{nominal} typing, a type is identified by its labels. 
PG-SB primarily targets GQL graph types with nominal typing through label sets~\cite{iso39075}. Every node (resp. edge) type is identified by its exact label set, and carries property descriptions, endpoint pairs, and cardinalities (\autoref{sec:ground_truth}). 
In PG-Schema terms, reference types are closed types with at most one type per label set. 
Scoring needs two relaxations of a GQL graph type. 
First, a reference edge type collects all endpoint pairs observed for its label set; in GQL it corresponds to one edge type per pair. 
Second, the schema discovery lets a method assign a node to a type whose label set contains the node's labels, so that unlabeled nodes can be typed; in a GQL system this amounts to adding the missing labels. 
Methods do not require to emit  a PG-Schema syntax, or other features beyond this convention 
(inheritance, keys, open types).

\mpara{Preliminaries.}
We first recall the PG data model and the schema abstractions used by 
our formalization. 
We then introduce the notation required to define the 
problem.
Let $\mathcal{L}$ be the universe of labels, $\mathcal{K}$ the universe of property keys,  $\mathcal{D}$ the universe of property values, $\mathcal{DT}$ a finite set of data types, and $Req$ = \{\textsc{Mandatory}, \textsc{Optional}\}. A \emph{record} is a finite-domain partial function 
$o : \mathcal{K} \rightharpoonup \mathcal{D}$ (key-value pair)~\cite{DBLP:journals/pacmmod/AnglesBD0GHLLMM23}.
We denote the set of all records by $\mathcal{R}$.

\begin{definition}[Property Graph~\cite{DBLP:journals/pacmmod/AnglesBD0GHLLMM23}]\label{def:pg} 
A property graph is a tuple $G = (V, E, \rho, \lambda, \pi),$ where
    $V$ and $E$ are disjoint finite sets of nodes and edges, respectively,
    $\rho : E \xrightarrow{} (V \times V)$ is a total function mapping edges to ordered pairs of nodes,
    $\lambda : (V \cup E) \xrightarrow{} 2 ^ \mathcal{L}$ assigns to each node/edge a finite (possibly empty) set of labels, and
        $\pi : (V \cup E) \times \mathcal{K} \xrightarrow{} \mathcal{D}$ is a partial function returning the (single) value of key $k \in \mathcal{K}$ on element $x \in (V \cup E) $, if present.
\end{definition}

\noindent Despite the popularity of PGs, the notion of \emph{type} remains inconsistent across works.
Some treat each label as a type, while several datasets{~\cite{DBLP:conf/sigmod/ErlingALCGPPB15,fontugne2024wisdom,himmelstein2017hetionet,icij_bahamas,takemura2015synaptic,takemura2017connectome}} define types through sets of co-occurring labels.
In integration scenarios, same concepts may use different labels (e.g., \texttt{Person} vs \texttt{Human}), whereas hierarchical datasets may use overly generic labels (e.g., \texttt{Entity}, \texttt{Actor} in datasets like CIDOC CRM{~\cite{CIDOC_CRM}}).
These inconsistencies, accompanied by missing labels and sparse properties, make schema-related tasks challenging. We define node and edge types in PGs as follows:

\begin{definition}[Node Type]\label{def:node_type}
A node type is a tuple $V_s = (\lambda_n, \pi_n)$, where $\lambda_n \subseteq \mathcal{L}$ is a finite (possibly empty) set of labels,
and $\pi_n \subseteq \mathcal{K} \times \mathcal{DT} \times Req$ is a finite set of property descriptions.
\end{definition}

\noindent We make no assumption that distinct labels in $\lambda_n$ form a hierarchy or that single-label and multi-label types are related. A node type $V_s$ with label set $\lambda_n = \{Actor, Person\}$ is distinct from another node type $V_s'$ with $\lambda_n' = \{Person\}$, reflecting the fact that PG semantics do not enforce subtype relationships between labels ({\autoref{fig:horizontal-labels}}).

\begin{definition}[Edge Type]\label{def:edge_type}
An edge type is a tuple $E_s = (\lambda_e, \pi_e, \rho_e, \mathcal{C}_e)$, where
    $\lambda_e \subseteq \mathcal{L},$ with $\lambda_e \neq \varnothing$ is a finite, non-empty set of labels,
    $\pi_e \subseteq \mathcal{K} \times \mathcal{DT} \times Req$ is a finite set of property descriptions,
    $\rho_e \subseteq V_s \times V_s$, with $\rho_e \neq \varnothing$, is a finite, non-empty set of ordered (source, target) node-type pairs,     $\mathcal{C}_e = (c_{\min}, c_{\max})$, with $c_{\min} \in \mathbb{N}$ and $c_{\max} \in \mathbb{N}\cup\{\infty\}$, $c_{\min} \le c_{\max}$, is the minimum and maximum cardinality from source to target.
\end{definition}

\noindent Allowing $\rho_e$ to contain multiple pairs reflects that the same edge label may connect different combinations of node types (e.g., $\rho_e^K$ in \autoref{ex:example2}).

\examplebox{
\begin{exmp}
\label{ex:example2}

\textbf{Node and Edge Types from \autoref{fig:pg-acm1}.}
For simplicity, we assume the unlabeled node $v_a$ has type $V_{Actor:Person}$.
We mark mandatory keys with $*$; unmarked keys are optional.

\textbf{Node Types:}

$V_{Actor:Person} = $ $(\{\texttt{Actor}$, $\texttt{Person}\},$
$\{(\texttt{name}^{*}$, $\texttt{string}),$
$(\texttt{hobby}^{*}$, $\texttt{string}),$
$(\texttt{gender}$, $\texttt{string})\})$.

$V_{Human} =$ $(\{\texttt{Human}\},$
$\{(\texttt{name}^{*}$, $\texttt{string}),$
$(\texttt{bday}^{*}$, $\texttt{date})\})$.

$V_{Post} =$ $(\{\texttt{Post}\},$
$\{(\texttt{imgFile}$, $\texttt{string}),$
$(\texttt{content}$, $\texttt{string})\})$.

$V_{Actor:Org} =$ $(\{\texttt{Actor}$, $\texttt{Org}\},$
$\{(\texttt{name}^{*}$, $\texttt{string})\})$.

\textbf{Edge Types:}

$E_{KNOWS} =$ $(\{\texttt{KNOWS}\},$
$\{(\texttt{since}$, $\texttt{int})\},$
$\rho_e^K,$ $(0,\infty)$,
where $\rho_e^K = \{(V_{Actor:Person}$, $V_{Actor:Person}),$
$(V_{Actor:Person}$, $V_{Human})\}$.

$E_{LIKES} =$ $(\{\texttt{LIKES}\}$, $\emptyset$, $\rho_e^L$, $(0,\infty)$,
where $\rho_e^L =$ $\{(V_{Actor:Person}$, $V_{Post}),$
$(V_{Human}$, $V_{Post})\}$.

$E_{WORKS\_AT} =$ $(\{\texttt{WORKS\_AT}\}$, $\emptyset$, $\rho_e^W$, $(1,1))$,
where $\rho_e^W =$ $\{(V_{Actor:Person}$, $V_{Actor:Org}),$
$(V_{Human}$, $V_{Actor:Org})\}$.
\end{exmp}
}

\noindent 
We assemble the aforementioned and construct the schema as:

\begin{definition}[Schema Graph]\label{def:schema_graph}
A schema graph is a tuple  $S_G = (V_s, E_s)$, where $V_s$ is a finite set of node types, and $E_s$ is a finite set of edge types.
\end{definition}

\begin{definition}[{Nominal Schema}]\label{def:nominal}
A schema graph $S_G=(V_s,E_s)$ is \emph{nominal} if no two node types in $V_s$ have the same label set and no two edge types in $E_s$ have the same label set.
\end{definition}

\noindent PG-SB's reference schemas are  explicitly nominal (\autoref{sec:ground_truth}), but we also examine 
alternatives (\autoref{sec:stress}).

\mpara{Problem Statement.}
We now define the schema discovery problem.
Given a property graph $G$, the goal is to produce (i) a schema graph $S_G$, and (ii) total assignment functions $\tau_V$ and $\tau_E$ that map every node and every edge of $G$, respectively, to a discovered type.

\begin{definition}[Schema Discovery for Property Graphs]\label{def:discovery}
Given a property graph $G = (V, E, \rho, \lambda, \pi)$, return a tuple 
$\mathcal{SD}(G) = (S_G, \tau_V, \tau_E)$,
where:
 
\begin{itemize}[noitemsep, topsep=0pt, left=0pt]
    \item $S_G = (V_s, E_s)$ is a schema graph,
    \item $\tau_V : V \to V_s$ is a total function such that $\forall v \in V$, 
    if $\tau_V(v)=v_s=(\lambda_n,\pi_n)$, then 
    $\lambda(v) \subseteq \lambda_n$, 
    every mandatory property declared in $\pi_n$ is present in $v$, 
    and for every property $k$ defined on $v$, there exists a declaration 
    $(k,dt,Req) \in \pi_n$ such that the value of $k$ in $v$ 
    belongs to the 
    inferred data type $dt$.
    \item $\tau_E : E \to E_s$ is a total function such that $\forall e \in E$, 
    if $\tau_E(e)=e_s=(\lambda_e,\pi_e,\rho_e,\mathcal{C}_e)$ and $\rho(e)=(u,w)$, then 
    $(\tau_V(u),\tau_V(w))\in\rho_e$, 
    every mandatory property declared in $\pi_e$ is present in $e$, 
    and for every property $k$ defined on $e$, there exists a declaration 
    $(k,dt,Req) \in \pi_e$ such that the value of $k$ in $e$ belongs to the 
    inferred  data type $dt$.
\end{itemize}
\end{definition}

\noindent 
Intuitively, $\tau_V$ assigns a node type to every node in $G$ and $\tau_E$ assigns an edge type to every edge, which comply with their respective properties and constraints.
\autoref{def:discovery} allows different types to share a label set, so the output is not required to be nominal. A method may split \texttt{Person} nodes into two types due to their properties. This output is valid. Since the reference keeps one \texttt{Person} type, the assignment metrics (\autoref{sec:eval}) score this as a fragmentation of that type.

\examplebox{
\begin{exmp}
\textbf{Schema Discovery Output for \autoref{fig:pg-acm1}.}

A schema discovery result of \autoref{fig:pg-acm1} is: 
$\mathcal{SD}(G) = (S_G,\tau_V,\tau_E)$, where 
$S_G = (V_s,E_s)$ with 
$V_s = \{V_{Actor:Person}, V_{Human}, V_{Post}, V_{Actor:Org}\}$ and 
$E_s = \{E_{Knows}, E_{Likes}, E_{WorksAt}\}$.

\noindent\textbf{Node assignment function:}
$\tau_V(v_b)=V_{Human}$, 
$\tau_V(v_a)=V_{Actor:Person}$, 
$\tau_V(v_j)=V_{Actor:Person}$, 
$\tau_V(v_{p1})=V_{Post}$, 
$\tau_V(v_{p2})=V_{Post}$, 
$\tau_V(v_{org})=V_{Actor:Org}$.

\noindent\textbf{Edge assignment function:}
$\tau_E(e_1)=E_{Knows}$, 
$\tau_E(e_2)=E_{Knows}$, 
$\tau_E(e_3)=E_{Likes}$, 
$\tau_E(e_4)=E_{Likes}$, 
$\tau_E(e_5)=E_{WorksAt}$, 
$\tau_E(e_6)=E_{WorksAt}$, 
$\tau_E(e_7)=E_{WorksAt}$.

\end{exmp}
}

\noindent Thus, the goal of schema discovery is not only to find the types that exist in a property graph, but also to assign all the instances of the graph to their appropriate node/edge type.
Real-world PGs are typically incomplete: nodes might contain only a subset of expected properties, labels may be missing or inconsistently assigned, and edge types may not always be explicit.
To adapt to this loose structuring, we introduce the notion of \emph{patterns} (\autoref{def:node_pattern}, \ref{def:edge_pattern}) to capture the representations found and to support schema discovery even under inconsistent label annotation. Node and edge patterns are derived from \emph{instances}, defined below, by structural abstraction.

\begin{definition}[Node Instance]\label{def:node_instance}
A node instance of a property graph $G = (V, E, \rho, \lambda, \pi)$ is an element $v \in V$ together with its label set $\lambda(v) \subseteq \mathcal{L}$, and its property record $\pi(v) \in \mathcal{R}$.
\end{definition}
\begin{definition}[Edge Instance]\label{def:edge_instance}
An edge instance of a property graph $G = (V, E, \rho, \lambda, \pi)$ is an element $e \in E$ together with its label set $\lambda(e) \subseteq \mathcal{L}$, its property record $\pi(e) \in \mathcal{R}$, and its endpoints $\rho(e) = (u,w)$ where $u,w \in V$.
\end{definition}

\examplebox{
\begin{exmp}
\textbf{Node and Edge Instances from \autoref{fig:pg-acm1}.}

\textbf{Node Instances:}
\begin{itemize}[noitemsep, topsep=0pt, left=0pt]

\item $v_{b}$:
$\lambda(v_{b})=\{\texttt{Human}\}$,
$\pi(v_{b})=\{\texttt{name}\mapsto\texttt{Dwight},\texttt{bday}\mapsto\texttt{1/20/1970}\}$.

\item $v_{a}$:
$\lambda(v_{a})=\emptyset$,
$\pi(v_{a})=\{\texttt{name}\mapsto\texttt{Pam},\texttt{hobby}\mapsto\texttt{art}\}$.

\item $v_{j}$:
$\lambda(v_{j})=\{\texttt{Person},\texttt{Actor}\}$,
$\pi(v_{j})=\{\texttt{name}\mapsto\texttt{Jim},\texttt{gender}\mapsto\texttt{male},\texttt{hobby}\mapsto\texttt{sports}\}$.

\item $v_{p1}$:
$\lambda(v_{p1})=\{\texttt{Post}\}$,
$\pi(v_{p1})=\{\texttt{imgFile}\mapsto\texttt{img.png}\}$.

\item $v_{p2}$:
$\lambda(v_{p2})=\{\texttt{Post}\}$,
$\pi(v_{p2})=\{\texttt{content}\mapsto\texttt{"Parkour!"}\}$.

\item $v_{org}$:
$\lambda(v_{org})=\{\texttt{Actor},\texttt{Org.}\}$,
$\pi(v_{org})=\{\texttt{name}\mapsto\texttt{The Office}\}$.

\end{itemize}
\textbf{Edge Instances:}
\begin{itemize}[noitemsep, topsep=0pt, left=0pt]

\item $e_1$:
$\lambda(e_1)=\{\texttt{KNOWS}\}$,
$\rho(e_1)=(v_{a},v_{j})$,
$\pi(e_1)=\emptyset$.

\item $e_2$:
$\lambda(e_2)=\{\texttt{KNOWS}\}$,
$\rho(e_2)=(v_{a},v_{b})$,
$\pi(e_2)=\{\texttt{since}\mapsto\texttt{2005}\}$.

\item $e_3$:
$\lambda(e_3)=\{\texttt{LIKES}\}$,
$\rho(e_3)=(v_{b},v_{p1})$,
$\pi(e_3)=\emptyset$.

\item $e_4$:
$\lambda(e_4)=\{\texttt{LIKES}\}$,
$\rho(e_4)=(v_{j},v_{p2})$,
$\pi(e_4)=\emptyset$.

\item $e_5$:
$\lambda(e_5)=\{\texttt{WORKS\_AT}\}$,
$\rho(e_5)=(v_{a},v_{org})$,
$\pi(e_5)=\emptyset$.

\item $e_6$:
$\lambda(e_6)=\{\texttt{WORKS\_AT}\}$,
$\rho(e_6)=(v_{b},v_{org})$,
$\pi(e_6)=\emptyset$.

\item $e_7$:
$\lambda(e_7)=\{\texttt{WORKS\_AT}\}$,
$\rho(e_7)=(v_{j},v_{org})$,
$\pi(e_7)=\emptyset$.

\end{itemize}
\end{exmp}
}

\noindent While instances represent 
data elements, we define \emph{patterns} as the structural abstraction of these instances by considering only their label sets and the set of property keys.
A node (resp. edge) type might be associated with multiple node (resp. edge) patterns, allowing us to capture and handle noisy or incomplete data.
PG-SB uses them to compute the choke-point indicators (\autoref{sec:pgsb}). 
Data types are left out of patterns because the stored representation of a value can depend on ingestion.

\begin{definition}[Node Pattern]\label{def:node_pattern} 
A node pattern is a tuple $T_{Vp} = (L, K)$, where  $L \subseteq \mathcal{L}$ is a set of labels and $K \subseteq \mathcal{K}$ is a set of property keys. 
Two node patterns $T_{Vp}=(L,K)$ and $T_{Vp'}=(L',K')$ are distinct, if $L \neq L'$ or $K \neq K'$. 
\end{definition}

\begin{definition}[Edge Pattern]\label{def:edge_pattern} 
An edge pattern is a tuple $T_{Ep} = (L, K, R)$, where  $L \subseteq \mathcal{L}$ is the set of edge labels, $K \subseteq \mathcal{K}$ is a set of property keys, and  $R = (L_s, L_t)$ where $L_s, L_t \subseteq \mathcal{L}$ specify the source and target node label sets, respectively. 
Two edge patterns $T_{Ep}=(L,K,R)$ and $T_{Ep'}=(L',K',R')$ are distinct, if $L \neq L'$, or $K \neq K'$, or $R \neq R'$. \end{definition}

\examplebox{
\begin{exmp}
\textbf{Node \& Edge Patterns from \autoref{fig:pg-acm1}.} $\emptyset$ indicates no labels or keys.

\textbf{Node Patterns:}
\begin{itemize}[noitemsep, topsep=0pt, left=0pt]

\item $T_{Vp1} = (\{\texttt{Human}\},\{\texttt{name},\texttt{bday}\})$.

\item $T_{Vp2} = (\emptyset,\{\texttt{name},\texttt{hobby}\})$.

\item $T_{Vp3} = (\{\texttt{Person},\texttt{Actor}\},\{\texttt{name},\texttt{gender},\texttt{hobby}\})$.

\item $T_{Vp4} = (\{\texttt{Post}\},\{\texttt{imgFile}\})$.

\item $T_{Vp5} = (\{\texttt{Post}\},\{\texttt{content}\})$.

\item $T_{Vp6} = (\{\texttt{Actor},\texttt{Org.}\},\{\texttt{name}\})$.

\end{itemize}
\textbf{Edge Patterns:}
\begin{itemize}[noitemsep, topsep=0pt, left=0pt]

\item $T_{Ep1} = (\{\texttt{KNOWS}\},\emptyset,(\emptyset,\{\texttt{Person},\texttt{Actor}\}))$.

\item $T_{Ep2} = (\{\texttt{KNOWS}\},\{\texttt{since}\},(\emptyset,\{\texttt{Human}\}))$.

\item $T_{Ep3} = (\{\texttt{LIKES}\},\emptyset,(\{\texttt{Human}\},\{\texttt{Post}\}))$.

\item $T_{Ep4} = (\{\texttt{LIKES}\},\emptyset,(\{\texttt{Person},\texttt{Actor}\},\{\texttt{Post}\}))$.

\item $T_{Ep5} = (\{\texttt{WORKS\_AT}\},\emptyset,(\emptyset,\{\texttt{Actor},\texttt{Org.}\}))$.

\item $T_{Ep6} = (\{\texttt{WORKS\_AT}\},\emptyset,(\{\texttt{Human}\},\{\texttt{Actor},\texttt{Org.}\}))$.

\item $T_{Ep7} = (\{\texttt{WORKS\_AT}\},\emptyset,(\{\texttt{Person},\texttt{Actor}\},\{\texttt{Actor},\texttt{Org.}\}))$.

\end{itemize}
\end{exmp}
}
\noindent
Under the nominal target (\S\ref{sec:ground_truth}), types are obtained by merging the patterns that have the same label set. An alternative structural target could instead turn each pattern into a type (\S\ref{sec:sensitivity}). 

\mpara{Why the label-set grouping.} 
A graph can admit multiple valid schemas, and its instances alone cannot reveal which typing was intended by the data curator.
For instance, consider two nodes \texttt{Person}: Pam has \texttt{name} and \texttt{surname}, while Jim also has \texttt{bday}.
These could have been created in three ways:
\textit{(i) Two named types:}  \texttt{personType1:Person \{name, surname\}} and \texttt{personType2:Person \{name, surname, bday\}}, belonging to different types.
\textit{(ii) One named type:} \texttt{personType:Person \{name, surname, bday\}}, with all the properties optional.
\textit{(iii) No declared types:} the nodes are created using \texttt{CREATE (:Person \{name: 'Pam', surname: 'Beesly'\})} and \texttt{CREATE (:Person \{name: 'Jim', surname: 'Halpert', bday: date('1978-10-01')\})}.
When a method receives only graph instances, without schema or type declarations beyond the observed labels and properties, it cannot recover the intended typing.
PG-SB therefore primarily adopts the \emph{label-set convention} to construct one reference schema consistently across datasets. We select this grouping because it is  determined by the input graph without further modeling assumptions.
Additionally, it follows prior work on RDF schema inference, which shows that a complete descriptive schema can be inferred from sufficiently informative typed graphs~\cite{DBLP:journals/corr/abs-2107-04891}, and it is further motivated by dataset coherence~\cite{10.1145/1989323.1989340},
and by Characteristic Sets~\cite{10.1145/1989323.1989340,meimaris2017extended}, which summarize graph structure through recurring property signatures. 
This choice does not imply that other groupings are invalid, and thus we examine several targets (\S\ref{sec:sensitivity}).

\mpara{Schema Discovery Formal Properties.}
Further, we make explicit the \emph{formal properties} that a valid solution must satisfy. 
\textit{(a) Instance Coverage.}
From \autoref{def:discovery}, $\tau_V$ and $\tau_E$ are total functions. 
Every node (resp. edge) in $G$ should be assigned a node (resp. edge) type. \textit{(b) Connectivity Preservation.}
A schema discovery result should preserve instance-level connectivity at the type level. 
Specifically, for every edge $e \in E$, if $\tau_E(e)=e_s=(\lambda_e,\pi_e,\rho_e,\mathcal{C}_e)$ and $\rho(e)=(u,w)$, then the inferred source and target types must agree with the edge-type specification, i.e., $(\tau_V(u), \tau_V(w)) \in \rho_e$. 
This ensures that the schema graph faithfully abstracts the connectivity structure of the original property graph. \textit{(c) Property Soundness.}
The types should be consistent with the properties of the instances assigned to them. 
Formally, for every node $v \in V$, if $\tau_V(v)=v_s=(\lambda_n,\pi_n)$, then each property $k$ defined on $v$ must appear in $\pi_n$ with a compatible data type. 
Similarly, for every edge $e \in E$, if $\tau_E(e)=e_s=(\lambda_e,\pi_e,\rho_e,\mathcal{C}_e)$, then each property $k$ defined on $e$ must appear in $\pi_e$ with a compatible data type. 
This requirement ensures that inferred type signatures faithfully abstract the observed property structure of the graph.

\mpara{Relation to PG-Schema.} 
PG-Schema~\cite{DBLP:journals/pacmmod/AnglesBD0GHLLMM23} defines typing semantics and validation, and shows how a schema can be generated from graph instances.
For evaluation, we require methods to assign each node and edge to a type, allowing us to compare the discovered assignments with a reference.
We also distinguish validity on the input graph from agreement with the reference schema.
Since multiple schemas can be valid for the same graph, we use a consistent convention to construct one reference schema per dataset (\autoref{sec:ground_truth}).
Finally, we use patterns to capture observed variations in labels, properties, and endpoints and to characterize the benchmark's choke points (\autoref{sec:pgsb}).
Together, these elements provide a specification and evaluation convention for the benchmark, rather than a new foundation for schema extraction.
\section{PG-SB Design and Datasets} 
\label{sec:pgsb}

\begin{figure}[!htbp]
\centering
\setlength{\abovecaptionskip}{4pt}%
\definecolor{hiveBlue}{HTML}{79AEEA}
\definecolor{hiveLime}{HTML}{A7C61A}
\definecolor{hiveGold}{HTML}{F1C21B}
\definecolor{hiveIndigo}{HTML}{6D79FF}

\tikzset{
  pgcircle/.style={
    circle,
    minimum size=1.5cm,
    align=center,
    font=\sffamily\bfseries
  },
  propset/.style={
    draw=black!35,
    fill=gray!12,
    thick,
    rounded corners=3pt,
    align=left,
    font=\sffamily\footnotesize,
    inner sep=3pt,
    text width=2.65cm
  },
  link/.style={
    draw=black!60,
    line width=0.8pt
  }
}

\providecommand{\propbox}[3]{%
  \node[propset, right=0.15cm of #1] (#2) {#3};
  \draw[link] (#1) -- (#2);
}

\centering

\begin{adjustbox}{max width=0.82\linewidth}
\begin{tikzpicture}
\node[pgcircle, fill=hiveBlue] (a1) at (0,0) {Person};
\node[pgcircle, fill=hiveBlue] (a2) at (5,0) {Person};
\propbox{a2}{a2_props}{
\textbf{age}: 25\\
\textbf{name}: Alice\\
\textbf{hobby}: padel
}
\node[pgcircle, fill=hiveBlue] (a3) at (10,0) {};
\propbox{a3}{a3_props}{
\textbf{name}: John\\
\textbf{email}: john@m.com\\
\textbf{age}: 26
}
\node[pgcircle, fill=hiveBlue] (b1) at (0,-2.3) {Person};
\propbox{b1}{b1_props}{
\textbf{age}: 30\\
\textbf{firstName}: Jim\\
\textbf{lastName}: Doe\\
\textbf{email}: jd@m.com\\
\textbf{modifiedAt}: 17/7/26\\
\textbf{hobby}: padel
}
\node[pgcircle, fill=hiveLime] (b2) at (5,-2.3) {Human};
\propbox{b2}{b2_props}{
\textbf{name}: Maria\\
\textbf{hobby}: tennis\\
\textbf{age}: 27
}
\node[pgcircle, fill=hiveGold] (b3) at (10,-2.3) {obs\_\$2};
\propbox{b3}{b3_props}{
\textbf{x}: 33.2\\
\textbf{y}: 5.56\\
\textbf{z}: 0.0\\
\textbf{isHuman}: true\\
\textbf{confidence}: 0.97\\
\textbf{boundingBox}: [320, 120, 412, 620]
}
\end{tikzpicture}
\end{adjustbox}
\caption{The same concept, different representations.}
\label{fig:person}
\Description{A person can appear under Person, Human or no label, with different combinations of properties.}
\medskip
\input{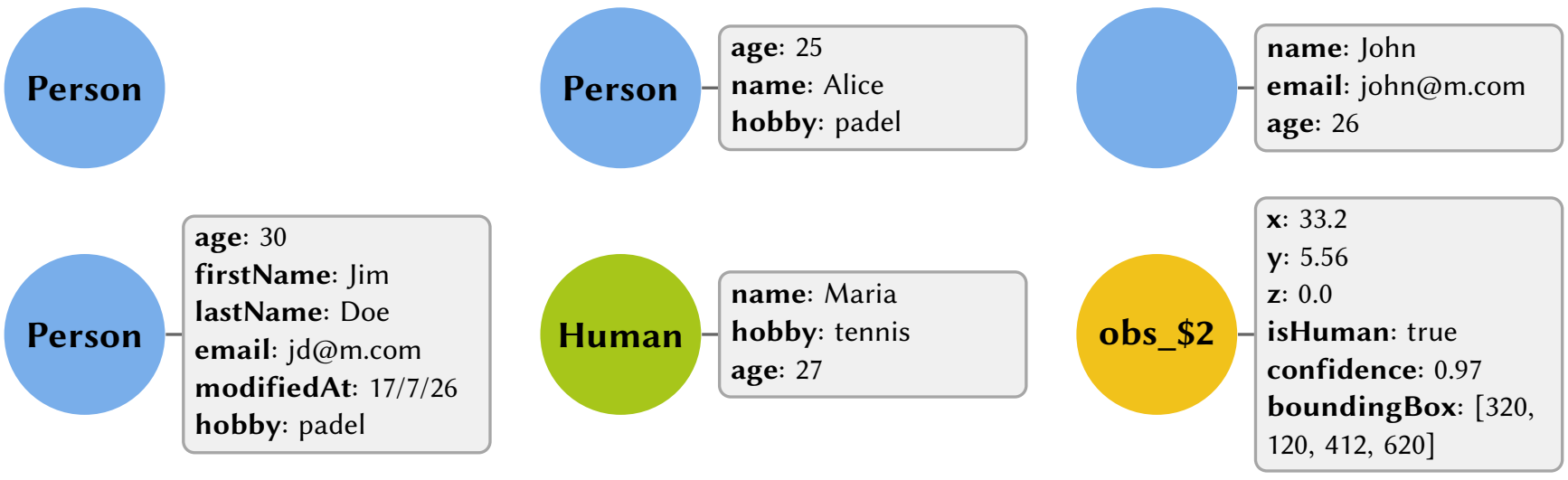}
\end{figure}

\mpara{Design Requirements.}
\label{sec:design}
The design of PG-SB is based on structural and practical challenges  reported in prior
works~\cite{DBLP:conf/edbt/BonifatiDM22,lissandrini2022knowledge,kondylakis2025property,DBLP:conf/caise/KondylakisETYP24,paton2024dataset,DBLP:journals/csur/AnglesABHRV17,sakr2021future,sideri2025hecate,sideri2025automate,pan2023large,ameryahia2026datagems}:
structural heterogeneity, ambiguous or inconsistent labeling, property
sparsity, schema inconsistencies, and scalability
limitations in real-world PG deployments.
{\autoref{fig:person}} illustrates \emph{structural heterogeneity}: although
all \emph{blue} nodes represent the same semantic type, \texttt{Person},
they have different properties---some include \texttt{email} or
\texttt{hobby}, others only \texttt{firstName}/\texttt{lastName}, and some
none at all. This complicates type inference, especially for
methods that rely on property co-occurrence. 
The same figure also highlights \emph{semantic inconsistency and implicit
typing}: one concept may appear under different labels (\texttt{Person},
\texttt{Human}), under the same term in different
languages (\texttt{Persona}, \texttt{Personne}), or under opaque,
system-generated types (\texttt{obs\_\$2}) whose semantics are only
inferable via properties (\texttt{isHuman=true}), showing the difficulty
of relying solely on labels.
{\autoref{fig:horizontal-labels}} shows \emph{multi-label ambiguity}.
Nodes may carry multiple labels such as \{\texttt{Actor}, \texttt{Person}\}
or \{\texttt{Actor}, \texttt{Organization}\}, yet PGs enforce
no rules on how labels interact: should \texttt{Actor} be 
a supertype of
\texttt{Person} and \texttt{Organization}, or merely
an occupation of a \texttt{Person}? 

\begin{table*}[!htbp]
\centering
\caption{Dataset information and quantitative choke point scores.}
\label{tab:datasets_and_cps}
\setlength{\tabcolsep}{1.4pt}
\scriptsize
\resizebox{\textwidth}{!}{%
\begin{tabular}{l r r r r r r r r r r | r r r c r r r r r}
\toprule
\multirow{2}{*}{\textbf{Dataset}}
  & \multicolumn{10}{c|}{\textbf{Dataset characteristics}}
  & \multicolumn{9}{c}{\textbf{Choke point attributes}} \\
\cmidrule(lr){2-11} \cmidrule(lr){12-20}
 & Nodes & Edges
 & \shortstack{Node\\Types} & \shortstack{Edge\\Types}
 & \shortstack{Node\\Labels} & \shortstack{Edge\\Labels}
 & \shortstack{Node\\Pat.} & \shortstack{Edge\\Pat.}
 & \shortstack{Total\\Prop.} & Size
 & \shortstack{$CP_1$\\\scriptsize np/nt}
 & \shortstack{$CP_2$\\\scriptsize \%unl.}
 & \shortstack{$CP_3$\\\scriptsize avg lab.}
 & \shortstack{$CP_4$\\\scriptsize syn.}
 & \shortstack{$CP_5$\\\scriptsize \#n pat.}
 & \shortstack{$CP_6$\\\scriptsize ep/et}
 & \shortstack{$CP_7$\\\scriptsize n+e}
 & \shortstack{$CP_8$\\\scriptsize density}
 & \shortstack{$CP_9$\\\scriptsize  deg.} \\
\midrule
StarWars & 260       & 611         &  6 &  4 &  6 &  4 &    6 &   10 &  46 & 45\,KB
         &  1.00 & 0\% & 1.00 & {0} &    6 &  2.50 & 871   & 9.07e-3 & 4.70  \\
POLE     & 61K    & 105K     & 11 & 16 & 11 & 16 &   17 &   17 &  31 & 12.4\,MB
         &  1.55 & 0\% & 1.00 & {0} &   17 &  1.06 & 167K  & 2.79e-5 & 3.43  \\
MB6      & 486K   & 961K     &  5 &  3 & 10 &  3 &   52 &    9 &  34 & 22\,MB
         & 10.40 & 0\% & 2.02 & {0} &   52 &  3.00 & 1.4M  & 4.07e-6 & 3.95  \\
HET.IO   & 47K    & 2.2M   & 11 & 16 & 12 & 16 &   14 &   38 &  23 & 400\,MB
         &  1.27 & 0\% & 2.00 & {0} &   14 &  2.38 & 2.3M  & 1.02e-3 & 95.69 \\
FIB25    & 802K   & 1.6M   &  5 &  3 & 10 &  3 &   31 &    9 &  33 & 36.2\,MB
         &  6.20 & 0\% & 2.11 & {0} &   31 &  3.00 & 2.4M  & 2.52e-6 & 4.05  \\
ICIJ     & 2.0M & 3.3M  &  6 & 14 &  5 & 14 &  208 &  102 &  38 & 474.7\,MB
         & 34.67 & 0\% & 1.00 & {0} &  208 &  7.29 & 5.4M  & 8.21e-7 & 3.31  \\
Cord19   & 5.4M & 5.7M   & 16 & 16 & 16 & 16 &   90 &   16 &  43 & 290.6\,MB
         &  5.63 & 0\% & 1.00 & {0} &   90 &  1.00 & 11.2M & 1.90e-7 & 2.09  \\
Twitch   & 4.6M & 10M  &  5 &  6 &  5 &  6 &    6 &    9 &   7 & 472\,MB
         &  1.20 & 0\% &   1.00   & {0} &    6 &  1.50 & 14.8M & 4.60e-7 & 4.31  \\
LDBC     & 3.1M & 17.2M  & 11 & 15 & 14 & 15 &   12 &   25 &  20 & 451\,MB
         &  1.09 & 0\% & 1.96 & {0} &   12 &  1.67 & 20.4M & 1.71e-6 & 10.85  \\
IYP      & 35.2M& 172.3M & 89 & 25 & 33 & 25 & 1210 & 1708 & 524 & 10.1\,GB
         & 13.60 & 0\% &   1.35   & {0} & 1210 & 68.32 & 208M  & 1.39e-7 & 9.78  \\
\bottomrule
\end{tabular}}
\end{table*}

To systematically characterize these stress conditions, we adopt the notion
of \emph{choke points}~\cite{kotsev2016benchmarking,boncz2013ldbc,boncz2013tpc}:
characteristics that deliberately stress particular technical aspects of a
system. In our setting, a choke point (CP) is a structural or semantic
property of the data that challenges schema discovery, e.g., by introducing
ambiguity, weakening the signals that distinguish types, or increasing the
computational effort. 
Each CP is specified along three axes:
(i) how the corresponding graph characteristic is quantified (\autoref{tab:datasets_and_cps});
(ii) which configurable benchmark parameters, called \emph{knobs},
are used to vary it (\autoref{sec:methodology}); and
(iii) which original datasets already exhibit that characteristic.
Changing a knob's value controls the extent of the corresponding graph modification. A single knob may affect several $CP$ indicators, so knobs do not necessarily isolate individual $CP$s (\autoref{tab:cp-trigger}).
From the aforementioned, we define the following $CP$s:

\begin{itemize}[noitemsep, topsep=0pt, left=0pt]

    \item \textbf{$CP_1$ -- Structural node heterogeneity:} instances of the same semantic type exhibit diverse property combinations.  
    \emph{Operationalization:} ratio $\frac{\#\text{node patterns}}{\#\text{node types}}$.

    \item \textbf{$CP_2$ -- Missing labels:} nodes may lack labels even though their properties imply a type.  
    \emph{Operationalization:} $\%$ of unlabeled nodes.

    \item \textbf{$CP_3$ -- Multi-label annotation:} nodes carry multiple labels, whose relationships/hierarchies are not implied\footnote{%
    In ontology-derived datasets (e.g., CIDOC CRM), types may include classes from a hierarchy, although this depends on how the graph is constructed.
    Label co-occurrence alone does not establish hierarchies.
    For example, even if all nodes labeled \texttt{Person}, \texttt{Student}, or \texttt{Professor} also carry the label \texttt{Athlete}, this does not imply that \texttt{Athlete} is a superclass.
    However, hierarchies, when specified, do not need to form a tree.
    }.
    \emph{Operationalization:} average labels per labeled node.

     \item \textbf{$CP_4$ -- Synonymous labels:} different labels refer to the same concept depending on modeling context.
    \emph{Operationalization:} number of unordered pairs of distinct labels identified as synonymous, divided by $\binom{|\mathcal{L}_G|}{2}$, where $\mathcal{L}_G$ is the set of labels of the dataset.

    \item \textbf{$CP_5$ -- Node pattern diversity:} 
    large number of distinct node patterns, each of which a method must process.
    \emph{Operationalization:} total number of distinct node patterns in the dataset.

    \item \textbf{$CP_6$ -- Structural edge heterogeneity:} instances of the same edge type exhibit diverse property combinations or endpoint label sets.
    \emph{Operationalization:} ratio $\frac{\#\text{edge patterns}}{\#\text{ edge types}}$.

    \item \textbf{$CP_7$ -- Scalability:} large graph size. \emph{Operationalization:} $|V|+|E|$.

     \item \textbf{$CP_8$ -- Graph density:} 
    fraction of possible directed node pairs that are connected; low values mean a sparse graph.
    \emph{Operationalization:} $|E|/(|V|(|V|-1))$.

    \item \textbf{$CP_9$ -- Connectivity:} 
    the average number of connections per node.
    \emph{Operationalization:} average node degree $2|E|/|V|$.

\end{itemize}
\begin{table}[!htbp]
\setlength{\abovecaptionskip}{4pt}%

\centering
\caption{Knobs \& affected $CP$s. $^{*}$Linked by definition.}
\label{tab:cp-trigger}
\scriptsize
\resizebox{0.72\linewidth}{!}{%
\begin{tabular}{lllll}
\toprule
\textbf{Knob family} & \textbf{Knob} & \textbf{Targets} & \textbf{Also changes} & \textbf{Datasets} \\
\midrule
Structural noise & $p^{V}_{prop}\uparrow$ & $CP_1$, $CP_5$$^{*}$ & none & All \\
                 & $p^{E}_{prop}\uparrow$ & $CP_6$ & none & ICIJ, IYP, HET.IO \\
\midrule
Labels           & $p_{label}>0$ & $CP_2$ & $CP_1$, $CP_5$, $CP_6$ & All \\
                 & dataset       & $CP_3$ & none & MB6, FIB25, ICIJ, IYP, HET.IO \\
                 & $p^{1}_{label}\uparrow$ & $CP_3$ & $CP_1$, $CP_5$, $CP_6$ & MB6, FIB25, ICIJ, IYP, HET.IO \\
\midrule
Synonymy         & $k>0$ & $CP_4$ & $CP_1$, $CP_5$, $CP_6$ & All \\
\midrule
Connectivity     & $p_{iso}\uparrow$  & $CP_8$, $CP_9$$^{*}$ & $CP_6$ & StarWars, HET.IO \\
                 & $p_{edge}\uparrow$ & $CP_8$, $CP_9$$^{*}$ & $CP_6$ & HET.IO, IYP \\
\midrule
Scalability      & $SF\uparrow$ & $CP_7$ & $CP_8$, $CP_9$ & LDBC \\
\bottomrule
\end{tabular}}

\end{table}
\mpara{Dependencies among $CP$s.} Some $CP$s are linked by definition (e.g., $CP_1$ with $CP_5$ and $CP_8$ with $CP_9$). Since perturbations never change the reference types ($n^{V}_{type}$ is fixed) and never delete nodes, $CP_1$ and $CP_5$ move together under every knob, and so do $CP_8$ and $CP_9$. $CP_5$ can show that datasets with similar ratios differ widely in pattern count (MB6: 52 patterns, $CP_1=10.4$; IYP: 1,210, $CP_1=13.6$), and the cost of pattern-based methods can rapidly proliferate (\S\ref{sec:stress}). Also,  $CP_9$ relates to $CP_6$, since the same degree may suffice when each edge type has one pattern or fall short when many.

\mpara{Downstream applications.}
\emph{Integration}~\cite{sideripg2rdf,rabbani2024transforming,bonifati2024transforming,hausler2026heterogeneity,devillez2026transformations} needs a schema to align types across sources; synonymous, missing, or combined labels ($CP2$--$CP4$) can split one concept into several types or merge distinct ones, leading to wrong alignments.
\emph{Validation}~\cite{bonifati2019schema,dumbrava2026expressive} uses the schema as the expected structure against which new or existing data are checked; if the property sets and endpoints are inferred inaccurately ($CP1$, $CP5$, $CP6$), valid data can be flagged as invalid or errors can pass unnoticed.
\emph{Query optimization}~\cite{sharma2025schema,Worteler2022Cardi-59450,bebee2026poseidon} uses the schema's type sizes, property availability, and connectivity to estimate selectivity and prune the search; heterogeneous patterns and sparse connectivity ($CP1$, $CP5$ -- $CP9$) can make these inaccurate.
\emph{Exploration}~\cite{sideri2026pg,chantharojwong2025lics,athinaiou2019vesel,chanthatrojwong2025pascal,zervos2026gss,lissandrini2020graph} gives users a compact overview of what the graph contains; label ambiguity and pattern diversity ($CP3$--$CP6$) can inflate the schema with many or unclear types.
Scale ($CP7$) affects all aformentioned~\cite{DBLP:conf/caise/KondylakisETYP24}.

\mpara{Datasets.}
\label{sec:datasets}
PG-SB unifies ten datasets (five real and five synthetic). 
Eight of them were used to evaluate PG-HIVE~\cite{PG-HIVE} (\autoref{sec:intro}), but this is the first time they are systematically combined into a unified benchmark
(i) with ground-truth references built by one uniform procedure,
(ii) dataset-level statistics
(\autoref{tab:datasets_and_cps}), and (iii) controlled stress scenarios.
For each dataset, we report the number of nodes, edges, types, labels, patterns, properties, and indicators associated with the $CPs$. \autoref{tab:datasets_and_cps} lists the indicators per dataset. StarWars~\cite{neo4j_starwars} is a small, clean sanity check with the highest density. POLE~\cite{neo4j_pole} has 11 types over 17 patterns ($CP_1$/$CP_5$). MB6~\cite{takemura2017connectome} and FIB25~\cite{takemura2015synaptic} have 5 types, 10 labels, and 52 and 31 patterns ($CP_1$, $CP_3$, $CP_5$, $CP_6$). HET.IO~\cite{himmelstein2017hetionet} attaches an integration label to every node and has a high degree ($CP_3$, $CP_9$). ICIJ~\cite{icij_bahamas} spreads 208 node and 102 edge patterns over 6 and 14 types ($CP_1$, $CP_5$, $CP_6$, $CP_7$). Cord19~\cite{covidgraph2021} has 16 types and 90 patterns ($CP_1$, $CP_5$, $CP_7$). Twitch~\cite{neo4j_twitch} is large and structurally homogeneous, a primarily test for $CP_7$. LDBC~\cite{DBLP:conf/sigmod/ErlingALCGPPB15,DBLP:journals/pvldb/SzarnyasWSSBWZB22} has a clean schema and its scale factors~\cite{angles2020ldbc} isolate $CP_7$ (\autoref{fig:scalability-runtimes}). IYP~\cite{fontugne2024wisdom} is the largest dataset, has 89 types over 1,210 node patterns and stresses $CP_1$, $CP_3$, $CP_5$, $CP_6$, and $CP_7$.
Only the node and edge type counts and $CP_1$ and $CP_6$, depend on the nominal reference (\autoref{def:nominal}): types are distinct label sets.
All other columns, 
are counted directly on the original graph. 
$CP_4=0$ denotes that no synonyms were injected; it does not certify that the source labels contain no synonymy. By mapping dataset statistics to $CP$s (\autoref{tab:cp-trigger}), PG-SB enables interpretable stress-testing 
under different conditions.

\section{Methodology}
\label{sec:methodology}

\subsection{CP Activation}
\label{sec:noise}
To assess robustness under imperfect data conditions (\autoref{fig:pg-acm1}–{\ref{fig:horizontal-labels}}), PG-SB injects perturbations into each dataset, replicating how datasets change once they reach real, inconsistent and uncurated settings.
\emph{Knobs} as already mentioned, 
are configurable parameters that control these perturbations. 
\autoref{tab:cp-trigger} lists each \emph{Knob} , the CP indicators it targets, those it may also affect, and the datasets used.

\mpara{Structural Noise ($p_{prop}$).}
Simulates incomplete or missing attributes: each property is independently removed with probability $p_{prop}$ (default $\{0\%-40\%\}$). Removal changes the patterns within each type: it can create new property subsets but can also collapse previously distinct patterns, so $CP_1$ and $CP_5$ are linked by definition, and removing edge properties likewise changes 
$CP_6$. \emph{Isolation variants:} $p^{V}_{prop}$ removes node properties and $p^{E}_{prop}$ edge properties.

\mpara{Label Removal ($p_{label}$).}
Curated public PG datasets enforce complete, consistent node labeling, which rarely holds in real-world datasets~\cite{lissandrini2022knowledge}. $p_{label} \in [0,1]$ is the probability of removing a node's entire label set\footnote{Only node labels are modified: relationships must have a type and cannot be unlabeled in existing PG systems. Structural noise still applies to edge properties.}; by default $p_{label} \in \{0\%, 50\%, 100\%\}$ ($100\%$: all nodes unlabeled). 
It activates $CP_2$ directly, while
new node patterns with no labels and edge patterns with empty endpoint label sets raise $CP_1$/$CP_5$ and $CP_6$. Whole-set removal leaves $CP_3$ unchanged. \emph{Isolation variant:} $p^{1}_{label}$ removes one label from a fraction of the multi-label nodes, which lowers $CP_3$ while every node stays labeled.

\mpara{Connectivity Degradation ($p_{edge}$, $p_{iso}$).}
Partial edge removal drops a fraction $p_{edge} 
$ of each node's edges, and node isolation samples a fraction $p_{iso} 
$ of nodes and removes all their edges. These knobs are most informative on densest graphs (StarWars, HET.IO), whereas natively sparse graphs (ICIJ, Cord19) are already sparse. Both leave nodes unchanged and change $CP_8$ and $CP_9$ together; by removing endpoint combinations, they can also lower $CP_6$.

\mpara{Synonymy Injection ($k$).}
For each node label, we use Gemini 3.5 Flash-Lite~\cite{gemini35flashlite} to generate alternative labels. 
We check that these are different  from existing and from each other. 
Each label is replaced independently with probability $q$. 
In complete injection $q=100\%$; in partial injection $q \in \{25\%,50\%\}$. 
A replacement is selected uniformly or with skewed probabilities (e.g., 80/20 for $k=2$ and 70/18/8/4 for $k=4$). 
Uniform injection is less common in real cases, while partial and skewed injection reflect vocabulary drift. Injection activates $CP_4$ and also affects $CP_1$, $CP_5$ and $CP_6$.

\mpara{Scalability ($SF$).}
We stress scalability ($CP_7$) using the LDBC-SNB scale factors $SF \in \{1, 3, 10, 30\}$, which grow the graph by up to two orders of magnitude while preserving the schema (\appendixautoref{tab:scale-factors}).

\subsection{Ground Truth (Reference Schema)}
\label{sec:ground_truth}
To construct the ground-truth schemas, we primarily follow a nominal schema inference strategy: for datasets where all nodes and edges are fully typed, the reference schema is derived 
from the original graph.
The reference schema $S^{gt}$ and assignments $\tau^{gt}_V,\tau^{gt}_E$ are constructed once, deterministically, on the original graph by applying the target and typing convention of \autoref{sec:schemadisc}.

Perturbations modify only the input of the evaluated methods. The evaluation is therefore not circular: methods must recover the original types from the evidence remaining in the perturbed input, including settings where the labels used to construct the reference types are partially or fully hidden. This procedure applies to all datasets without unlabeled nodes or edges; all ten PG-SB datasets satisfy this condition ($CP_2 = 0\%$ \autoref{tab:datasets_and_cps}). 
Imposing an external normative schema would presuppose one schema abstraction over others, biasing evaluation; PG-SB instead evaluates recovery of the type semantics represented by the original dataset. A direct consequence is that, on the original fully labeled graphs, grouping instances by exact label set reproduces the ground-truth partition, so the Labels-Only baseline (\autoref{sec:eval}) is near-perfect when all labels are retained;
clean-data results thus measure agreement with the source labeling convention, and the benchmark's discriminative power comes from the perturbed settings. For real datasets, we do not validate the reference against an external schema, so errors in the source labels carry over into the reference. For LDBC we compared the reference types with the published schema and found that they coincide. \S\ref{sec:sensitivity} reports a case study on HET.IO and ICIJ showing when the source labeling affects the scores.

Our reference construction is a descriptive inference procedure that fixes the evaluation target.
Explicit inputs and implementation make the convention reproducible, without making other valid groupings incorrect.
Let $G_0$ be the original graph, $G_\theta$ the perturbed input, and $S^{ref}_0$ the original reference. 
PG-SB compares discovery on $G_\theta$ with $S^{ref}_0$ and the original assignments restricted to surviving instances. 
Validity (\autoref{def:discovery}) is checked on the supplied graph $G_\theta$ and can disagree with $S^{ref}_0$. 
For example, if all occurrences of a property key are removed, a schema describing $G_\theta$ may omit that key even though it appears in $S^{gt}$.
A schema valid for $G_\theta$ can mark a partly removed key as optional and, under synonym injection, would contain additional labels. 
PG-SB scores recovery of the original reference in these cases.
Retaining most of the data does not guarantee identifiability. 
A key with $m$ occurrences disappears with probability $p_{prop}^{m}$. As such, two types become indistinguishable when the only feature that separates them is lost, e.g., their labels at $p_{label}=100\%$ when they share key patterns. Such features cannot be recovered, so scores reflect lost evidence as well as method errors.

\mpara{Node \& Edge Types.} In the nominal reference, ground-truth types group patterns by label set. For each distinct label set $L \subseteq \mathcal{L}$, the node type $V_s(L)$ aggregates all node patterns $T_{Vp} = (L, K)$ sharing $L$. Patterns with the same label set but different property-key combinations are therefore structural variants of one reference type, whereas different label combinations define distinct types (e.g., $\{\texttt{Actor},\texttt{Person}\}$ vs.\ $\{\texttt{Person}\}$, and $\{\texttt{Person}\}$ vs.\ $\{\texttt{Human}\}$). 
For edges, the nominal reference follows the same label-set grouping.
For each distinct edge label set $L_e \subseteq \mathcal{L}$, the edge type $E_s(L_e)$ aggregates all edge patterns $T_{Ep} = (L_e, K_e, R)$ with that label set, retaining the union of the observed property descriptions and endpoint signatures.
Its endpoint component is a \emph{set} of node-type pairs $\rho_e \subseteq V_s \times V_s$ (\autoref{def:edge_type}), and the correctness condition of \autoref{def:discovery} requires $(\tau_V(u),\tau_V(w)) \in \rho_e$ for each assigned edge $(u,w)$.
Endpoint signatures thus describe the connectivity variation of an edge type without participating in its identity: edge types, like node types, are identified by their label set alone, avoiding fragmenting a label such as \texttt{KNOWS} into one type per endpoint combination.
Aggregation is lossless (union-based), for both nodes and edges, no property or endpoint is discarded.

In an alternative structural reference, each distinct pattern  defines a separate type.
Thus, nodes with the same label set but different property-key sets are different reference types.
Similarly, edge endpoint signatures refer to structural node types, allowing node types with the same labels but different property-key sets to be distinguished.
The structural reference is used for profile P4 of the schema edit distance (\autoref{sec:eval}) and for the comparison of node assignments in \autoref{tab:casestudy}.
Both references and their instance assignments are constructed from the original graph and remain fixed across perturbations.
Additionally, we do not resolve synonymous labels beforehand, as doing so would require external semantic assumptions that may not reflect the modeling choices of the source dataset.
Consequently, merging naturally synonymous labels is penalized on the original datasets.
Synonymy robustness is evaluated separately through controlled synonym injection (\autoref{sec:noise}).

\mpara{Mandatory vs.\ Optional Properties.} For node type $V_s(L)$ with instance set $I(L) = \{v : \lambda(v) = L\}$, a property key $k$ is \textsc{Mandatory} if $k \in \mathrm{dom}(\pi(v))$ for every $v \in I(L)$, and \textsc{Optional} otherwise (resp. for edges). This shows whether a property is present in every 
instance, not whether an external domain model requires it.

\mpara{Property Data Types.}
Data types~\cite{tomaszuk2026gql} 
are extracted by exhaustively scanning all instances of the original graph and remain fixed across perturbations. 
For each property of a type, we infer a GQL data type from its observed values.
For numeric properties, we select the smallest compatible type within the type family of the values.
For example, if the values are integers, we select an integer type that can represent all of them (e.g., a property whose only observed value is $5$ is assigned type \texttt{UINT8}).
Other native values retain their type family, including booleans, strings, temporal values and byte strings~\cite{tomaszuk2026gql}. If a property contains values from different families, we assign it as \texttt{STRING}.

\mpara{Cardinalities.}
To assign the cardinalities $\mathcal{C}_e$ of a ground-truth edge type $E_s$, let $\mathcal{E}$ be the set of edges and, for $e\in\mathcal{E}$, let $\mathrm{s}(e)$ and $\mathrm{t}(e)$ denote its source and target nodes.
We define the out-degree w.r.t.\ $E_s$ as
$
deg^{out}_{E_s}(s)=\left|\left\{t \ \middle|\ \exists e\in\mathcal{E}:\ \mathrm{s}(e)=s,\ \mathrm{t}(e)=t,\ \tau_E(e)=E_s \right\}\right|,
$
and set
$
\mathcal{C}_e(E_s) = \bigl(\min_{s \in S(E_s)} deg^{out}_{E_s}(s),\ \max_{s \in S(E_s)} deg^{out}_{E_s}(s)\bigr),
$
where $S(E_s)=\{\mathrm{s}(e) : e\in\mathcal{E},\ \tau_E(e)=E_s\}$ is the set of source nodes with at least one outgoing $E_s$-edge; including compatible sources without such an edge would trivially force the minimum to $0$. $\mathcal{C}_e$ records only source-to-target (out-)cardinality, consistent with \autoref{def:edge_type}.

\subsection{Metrics}
\label{sec:eval}

We evaluate both the \emph{effectiveness} and \emph{efficiency}. 
We use \emph{assignment-level} metrics (micro/macro F1, AMI, ARI), which compare the partition induced by $\tau_V,\tau_E$ with $\tau^{gt}$, 
\emph{schema-level} metrics (edit distance, data-type error), which compare the discovered schema with $S^{gt}$ 
and \emph{efficiency} metrics (runtime, memory, tokens).
 
\mpara{Evaluation Objective.}
Given a PG $G$, a discovery method returns a schema together with assignment functions $\tau_V$ and $\tau_E$ that map every node and edge to a discovered type (\autoref{def:discovery}).
Every discovered type $t$ therefore \emph{induces a group}: the set of instances mapped to $t$ by the assignment functions, i.e., $c_t = \tau_V^{-1}(t)$ for node types (resp.\ $\tau_E^{-1}(t)$ for edge types).
Let $C = \{c_1,\dots,c_k\}$ denote the resulting collection of groups, one per discovered type.
We evaluate methods through these groups and the resulting schema, i.e., through the output required by \autoref{def:discovery}, 
so it applies to any method, clustering-based or not. Henceforth, we use \emph{group} for these instance sets and reserve \emph{cluster} for the structures of clustering-based methods.

\mpara{Type Assignment Evaluation.}
Since discovered type identifiers can be arbitrary and label information may be missing or multi-valued, direct label matching is not suitable.
For example, a method may return unnamed groups or type descriptions that are not directly comparable across systems.
Only for evaluation purposes, we 
associate each discovered group with the reference type most frequently represented among its assigned instances.
Recall that ground-truth types are identified by their label set (\autoref{sec:ground_truth}); accordingly, for a group $c_i$, let $L(v)$ denote the ground-truth label set of an instance $v \in c_i$.
The majority label set of $c_i$ is defined over label sets:
$
M(c_i) = \operatorname*{arg\,max}_{L \subseteq \mathcal{L}}
\big|\{ v \in c_i \mid L(v) = L \}\big|.
$

\examplebox{
\begin{exmp}
Consider nine nodes with two ground-truth types:
$
L(v_1)=L(v_2)=L(v_3)=L(v_4)=L(v_5)=\{\texttt{Person}\}, \quad
L(v_6)=L(v_7)=L(v_8)=L(v_9)=\{\texttt{Post}\}.
$
Assume that a schema discovery method assigns the nodes to two discovered types, inducing the groups:
$
c_1=\{v_1,v_2,v_3,v_6\}, \qquad
c_2=\{v_4,v_5,v_7,v_8,v_9\}.
$
 To evaluate the assignments, we associate each group with the ground-truth label set that occurs most frequently in that group.
In $c_1$, three out of four instances have a label set
$\{\texttt{Person}\}$, hence $M(c_1)=\{\texttt{Person}\}$. In $c_2$, three out of five
instances have label set $\{\texttt{Post}\}$, hence $M(c_2)=\{\texttt{Post}\}$.
Therefore, $v_1$, $v_2$, $v_3$, $v_7$, $v_8$, and $v_9$ are correctly assigned,
while $v_4$, $v_5$, and $v_6$ are misclassified.
\end{exmp}
}
\mpara{Majority-Based F1.}
For each group $c_i$, we predict its majority label set $M(c_i)$.
Let $c(v)$ denote the group to which instance $v$ is assigned. We then compute true positives (TP), false positives (FP), and false negatives (FN) per ground-truth type as follows:
 
    \noindent \textbf{TP:} an instance $v$ such that $M(c(v)) = L(v)$, counted for type $L(v)$,
    
    \noindent \textbf{FP:} an instance $v$ such that $M(c(v)) \neq L(v)$, counted against the \emph{predicted} type $M(c(v))$,
    
    \noindent \textbf{FN:} an instance $v$ such that $M(c(v)) \neq L(v)$, counted against its \emph{ground-truth} type $L(v)$.
 
\noindent
Each misassigned instance thus contributes one FP (to the type it is wrongly predicted as) and one FN (to the type it actually belongs to).
Precision, recall, and F1 are computed using \emph{micro \& macro averaging}:
$
\mathrm{P} = \frac{TP}{TP + FP},
\mathrm{R} = \frac{TP}{TP + FN},
\mathrm{F1} = \frac{2PR}{P + R}.
$
\emph{Micro-averaging} aggregates counts across the entire dataset before computing the score, ensuring that large groups and large datasets contribute proportionally to the final result.
\emph{Macro-averaging}, instead, computes F1 independently for each type $t \in \mathcal{T}$ and reports the unweighted average:
$
\mathrm{F1_{ma}} = \frac{1}{|\mathcal{T}|} \sum_{t \in \mathcal{T}} \mathrm{F1}_t,
$
assigning equal weight to every type regardless of its size, and thus being more sensitive to errors on rare or small types.
Both metrics support multi-label ground truth by treating each distinct label set as a separate type. 
An instance is correctly classified only if the majority label set of its group matches its ground-truth label set. 
This metric supports instance-level classification evaluation, but may not fully capture type fragmentation or merging. We therefore complement it with AMI and ARI.
 
\mpara{Adjusted Mutual Information (AMI)}
measures the agreement between the ground-truth partition and the discovered assignment types. It is based on mutual information but corrects for agreement expected by chance:
$
AMI(U,C)=
\frac{MI(U,C)-\mathbb{E}[MI(U,C)]}
{\max(H(U),H(C))-\mathbb{E}[MI(U,C)]},
$
where $U$ denotes the ground-truth partition, $C$ denotes the partition induced by the discovered type assignment (the groups defined above), $MI$ is mutual information, and $H$ is entropy. AMI is upper-bounded by 1, where 1 indicates perfect agreement and values close to 0 
indicate agreement comparable to a random assignment.
 
\mpara{Adjusted Rand Index (ARI)}
evaluates the pairwise agreement between 
$U$ and 
$C$, corrected for agreement expected by chance. A pair of instances \emph{agrees} if the two instances are placed in the same group in both partitions, or in different groups in both. Let $A(U,C)$ denote the fraction of instance pairs that agree, ARI normalizes it against its expected value under a random assignment:
$
ARI(U,C)=
\frac{A(U,C)-\mathbb{E}[A(U,C)]}
{1-\mathbb{E}[A(U,C)]}.
$
ARI equals 1 indicates perfect agreement and values close to $0$ indicate agreement no better than random.

\mpara{Edit-Distance.}
While F1, AMI, and ARI evaluate the agreement between discovered types and ground-truth types, they do not directly measure the similarity of the resulting schema and the ground truth. We therefore report an edit-distance between the ground-truth schema $S^{gt}$ and the discovered schema $S^{disc}$.
To examine how the comparison depends on the reference and the schema features considered, we define five scoring profiles, P0--P4. 
Profiles P0--P3 use the nominal reference and progressively include more features: P0 compares labels and edge endpoint label sets, P1 adds property keys, P2 adds data types, and P3 adds mandatory flags and cardinalities.
P4 uses the structural reference (i.e., patterns \autoref{def:node_pattern} \& \ref{def:edge_pattern}) and compares the same features as P2.
\begin{algorithm}[t]
\small
\caption{Profile-based schema edit distance}
\label{alg:profile-ed}
\KwIn{Reference schema $R$, discovered schema $D$, profile $p$}
\KwOut{Edit distance and normalized edit distance (\%)}
$R,D \leftarrow \operatorname{project}(R,p),\operatorname{project}(D,p)$\;
$C_V \leftarrow \operatorname{costMatrix}(R_V,D_V)$\;
$\pi_V \leftarrow \arg\min_{\pi}\sum_i C_V[i,\pi(i)]$\;
$c_V \leftarrow \sum_i C_V[i,\pi_V(i)]$\;
$D_E' \leftarrow \operatorname{mapEndpoints}(D_E,\pi_V)$\;
$C_E \leftarrow \operatorname{costMatrix}(R_E,D_E')$\;
$c_E \leftarrow \min_{\pi}\sum_i C_E[i,\pi(i)]$\;
\Return $(c_V+c_E,\;100(c_V+c_E)/(|R|+|D|))$\;
\end{algorithm}
\autoref{alg:profile-ed} computes the edit distance for a given profile $p$. It first projects both schemas onto the features of $p$ (line 1), and then matches the node types (lines 2--4) and the edge types (lines 5--7).

Each of the two stages starts by building a cost matrix $C$ that compares every reference type with every discovered type.
Row $i$ is a reference type $r_i$, column $j$ is a discovered type $d_j$, and the cell $C[i,j]$ is the number of edits needed to turn $d_j$ into $r_i$.
To compute it, let $A_p(t)$ contain one element for type $t$ itself and one for each of its features in $p$; $C[i,j]$ counts the elements that differ between $A_p(r_i)$ and $A_p(d_j)$.
For example, under P1, if both types have the label \texttt{Person} and the property \texttt{name}, but only one has \texttt{age}, then $C[i,j]=1$.
The matrix also stores the cost of leaving a type unmatched: $|A_p(r_i)|$ to add a missing reference type, and $|A_p(d_j)|$ to remove a discovered one.

Given the cost matrix of the node types, $C_V$, we select the one-to-one matching $\pi_V$ with the minimum total cost $c_V$ (lines 3--4).
We then use $\pi_V$ to replace the endpoints of the discovered edge types with their matched reference types (line 5), while unmatched endpoints stay distinct.
Finally, we build the cost matrix of the edge types, $C_E$, and obtain their cost $c_E$ in the same way (lines 6--7).

Connectivity Preservation requires $\rho_e$ to include the endpoint-type pair of every edge assigned to that type, but permits additional pairs.
Edit distance compares these pairs with the reference: adding, removing, or replacing an endpoint-type pair costs one edit.
For example, if the reference type \texttt{KNOWS} has the pairs $\{(A,B),(A,C)\}$, a discovered type with $\{(A,B),(A,C),(D,B)\}$ costs $1$ for the additional pair, and if the discovered type was $\{(A,B)\}$ costs $1$ for the missing pair.
Extra pairs can arise when nodes are assigned to different types than in the ground truth.

The total edit distance is the sum of the node and edge costs, $c_V+c_E$ (line 8).
Adding or removing a label, property key, data type, or constraint costs one edit.
Replacing a data type for the same property, a mandatory flag, or a cardinality also costs one edit, whereas replacing a label or property key counts as one removal and one addition.
A missing mandatory flag or cardinality is not imputed and costs one edit.
The normalized edit distance (Norm.\ ED) divides the total by $|R|+|D|$, the number of type and feature elements in the two projected schemas.
For $n$ node and $m$ edge types across both schemas, matching takes $O(n^3+m^3)$ time and $O(n^2+m^2)$ space.
Each stage is solved exactly as a linear assignment problem~\cite{kuhn1955hungarian}.
However, since the node mapping is chosen without considering edge costs, the resulting distance is an upper bound on the minimum cost over joint node and edge alignments, which is a graph edit distance problem and NP-hard in general~\cite{zeng2009comparing}.
This follows the bipartite approximation of graph edit distance~\cite{riesen2009approximate}, keeping the computation deterministic and polynomial.

\mpara{Time \& Memory Efficiency.} We report efficiency alongside the effectiveness metrics. We measure the wall-clock time of the discovery step as well as its memory usage. 
We also report the time to construct the references. The construction scans all instances, so that data types and mandatory flags are exact.
For the LLM baseline, we additionally report input/output tokens.

\section{Evaluating Existing Systems using PG-SB}
\label{sec:eval2}

\mpara{Setup.}
All experiments were conducted on a 4-node Spark Standalone cluster (Ubuntu 20.04.2 LTS, 38 cores per machine, SSD storage, Gigabit Ethernet) and Neo4j Community Edition v5.25. All configurations and code are publicly available\footnote{Datasets: \url{https://doi.org/10.5281/zenodo.18674598}}\footnote{GitHub: \url{https://github.com/sophisid/PG-SB}}.

\mpara{Methods.} 
PG-SB compares the current SOTA on schema discovery against five naive baselines and an LLM-assisted baseline.

\begin{itemize}[noitemsep, topsep=0pt, left=0pt]

\item \textbf{SchemI~\cite{lbath2021schema}.} Serializes the graph via Cypher into JSON, applies MapReduce-based type aggregation to find the extracted types.

\item \textbf{GMMSchema~\cite{DBLP:conf/edbt/BonifatiDM22}.} Infers node types using hierarchical clustering with Gaussian Mixture Models over label and property co-occurrence, the types are primarily determined by labels, and they use sampling to speed up the process.

\item \textbf{PG-HIVE~\cite{PG-HIVE}.} Combines LSH with label and structure-aware clustering to infer node/edge types, properties, data types, and cardinalities, without relying only on labels or properties.

\end{itemize}
\noindent  Note that for SchemI and GMMSchema, we made minor changes to the code to support unlabeled nodes.
The additional baselines are:

\begin{itemize}[noitemsep, topsep=0pt, left=0pt]

\item \textbf{All-in-One.} Puts all nodes into one cluster, assigned the majority type. Works as a lower bound.

\item \textbf{Labels-Only.} Groups nodes by their label set.

\item \textbf{Props-Only.} Groups nodes only by their property set.

\item \textbf{HDBSCAN.} Density-based clustering 
over binary label-and-property feature vectors.

\item \textbf{\oraclename.} Same feature vectors as HDBSCAN; $k$ is the true type count, giving it advantage over the methods.

\item \textbf{LLM-assisted.} Uses Gemini 3.5 Flash-Lite~\cite{gemini35flashlite} to assist the grouping by labels and property keys, using sampled values and relationships. Unlabeled nodes can be separated when their property sets differ, or even when sharing signatures but their values indicate different semantic types. 
\end{itemize}
\noindent All baselines share the same edge-type inference: two edges belong to the same type if they have the same relationship type and connect the same pair of node clusters.

\begin{figure}[!htbp]
\centering

\definecolor{colorSchemI}{RGB}{10,50,188}
\definecolor{colorGMM}{RGB}{160,48,64}
\definecolor{colorELSH}{RGB}{255,165,0}
\definecolor{colorAllInOne}{RGB}{90,90,90}
\definecolor{colorLabelOnly}{RGB}{220,20,60}
\definecolor{colorPropOnly}{RGB}{170,0,255}
\definecolor{colorHDBSCAN}{RGB}{0,170,170}
\definecolor{colorKMeans}{RGB}{0,130,0}
\providecommand{\legline}[2]{%
  \raisebox{0.5ex}{\tikz{\draw[#1] (0,0) -- (12pt,0);}}~#2%
}
\providecommand{\leglinemark}[3]{%
  \raisebox{0.5ex}{\tikz{
    \draw[thick, color=#1] (0,0) -- (12pt,0);
    \draw[color=#1, mark=#2, mark size=1.3pt, mark options={fill=#1, draw=#1}] plot coordinates {(6pt,0)};
  }}~#3%
}
\newcommand{\reviewlegentry}[2]{%
  \raisebox{0.5ex}{\tikz{\draw[/pgfplots/#1]
    plot coordinates {(0,0) (8pt,0) (16pt,0)};}}~#2}
\newcommand{\shortlegentry}[2]{%
  \raisebox{0.5ex}{\tikz{\draw[/pgfplots/#1, mark indices={2}, mark size=1.3pt]
    plot coordinates {(0,0) (6pt,0) (12pt,0)};}}~#2}
\newcommand{\scorelegend}{%
  {\centering\sffamily\fontsize{8}{10}\selectfont\setlength{\tabcolsep}{4pt}%
  \begin{adjustbox}{max width=\linewidth}
  \begin{tabular}{lll}
  \reviewlegentry{styleSchemI}{SchemI} &
  \reviewlegentry{styleLabelOnly}{Labels-Only} &
  \reviewlegentry{styleHDBSCAN}{HDBSCAN} \\
  \reviewlegentry{styleGMM}{GMMSchema} &
  \reviewlegentry{stylePropOnly}{Props-Only} &
  \reviewlegentry{styleKMeans}{K-Means} \\
  \reviewlegentry{styleELSH}{PG-HIVE} &
  \reviewlegentry{styleAllInOne}{All-in-One} &
  \reviewlegentry{styleLLM}{LLM} \\
  \end{tabular}
  \end{adjustbox}\par}}
\newcommand{\synonymlegend}{%
  {\centering\sffamily\fontsize{7}{9}\selectfont\setlength{\tabcolsep}{2pt}%
  \begin{adjustbox}{max width=\linewidth}
  \begin{tabular}{lll}
  \shortlegentry{styleSchemI}{SchemI} &
  \shortlegentry{styleLabelOnly}{Labels-Only} &
  \shortlegentry{styleKMeans}{K-Means} \\
  \shortlegentry{styleGMM}{GMMSchema} &
  \shortlegentry{stylePropOnly}{Props-Only} &
  \shortlegentry{styleHDBSCAN}{HDBSCAN} \\
  \shortlegentry{styleELSH}{PG-HIVE} &
  \shortlegentry{styleAllInOne}{All-in-One} &
  \shortlegentry{styleLLM}{LLM} \\
  \legline{thick, dashed, color=black}{Ground truth} & & \\
  \end{tabular}
  \end{adjustbox}\par}}
\begin{minipage}[b]{0.54\textwidth}
\centering
\input{tikzz/plots-avg}
\end{minipage}\hfill
\begin{minipage}[b]{0.435\textwidth}
\centering
\input{tikzz/synonymity-partial}
\end{minipage}
\par\smallskip
\begin{minipage}[t]{0.54\textwidth}
\scorelegend
\caption{Avg. scores across datasets for nodes (N) and edges (E), for all property-noise levels $p_{prop}$ $\in$ \{0\%, 10\%, 20\%, 30\%, 40\%\} and label-removal levels $p_{label}$ $\in$ \{0\%, 50\%, 100\%\} ($p_{label}$ = 100\%: fully unlabeled).}
\label{fig:f1score}
\Description{Rows pair node and edge scores at zero, half and complete label removal. Columns compare micro-F1, macro-F1, AMI, ARI and normalized edit distance as property noise increases.}
\end{minipage}\hfill
\begin{minipage}[t]{0.435\textwidth}
\synonymlegend
\caption{Number of node types under synonym injection, with (U) uniform and (S) skewed \mbox{replacement}. E.g., 2U25 denotes $k=2$, uniform selection, and 25\% \mbox{replacement}.}
\label{fig:cp4-types}
\Description{Each panel compares the number of node types inferred by the methods under uniform and nonuniform synonym injection for one dataset.}
\end{minipage}
\end{figure}

\mpara{Experiments.}
The benchmark executes all datasets across several perturbation scenarios.
In \autoref{fig:f1score}, we reuse the perturbation grid of PG-HIVE~\cite{PG-HIVE} varying $p_{prop} \in \{0\%,10\%,20\%,$ $30\%,40\%\}$ and label-removal levels
$p_{label} \in \{0\%,50\%,100\%\}$. While PG-HIVE reports only Micro-F1, we additionally evaluate Macro-F1, AMI, ARI, and normalized edit distance (Norm. ED).
This yields 150 evaluation cases per method, for all nine methods.
To further evaluate the systems, we test synonym injection with $k \in \{0,2,4\}$ LLM-generated alternatives per label (\autoref{fig:cp4-types}), including eight partial-replacement configurations with uniform or skewed selection.
We also introduce additional perturbation scenarios that vary $p_{iso} \in \{0\%,25\%,50\%\}$ and $p_{edge} \in \{0\%,25\%,50\%\}$ to evaluate connectivity (\autoref{fig:cp89-types}), yielding 90 additional test cases and reporting the number of inferred types. For all datasets, we measure execution time (\autoref{fig:exec_time}), the correctness of the data type inference (\autoref{fig:type_error}), and peak memory (\autoref{fig:memory}).
Additionally, we isolate node and edge property removal (\autoref{tab:isolation}), compare nominal and structural references on ICIJ and HET.IO (\autoref{tab:casestudy}), separate single-label from all-label removal (\autoref{tab:isolation-labels}), and report edge scores under isolated property removal (\autoref{tab:isolation-edges}).
To measure how the choice of reference and compared features affects scores, \autoref{tab:target-profiles} reports the mean Norm. ED under profiles P0--P4.
Lastly, for scalability, we use the LDBC scale factors (\autoref{tab:scale-factors}, \autoref{fig:scalability-runtimes}).
All scores average five runs. 
The LLM-assisted baseline is run once per configuration because of API cost, and we set a timeout of 24 hours\footnote{The detailed non-averaged results of \autoref{fig:f1score}, the time to construct the references, and the LLM prompt, configurations and token usage are available in the \href{https://github.com/sophisid/PG-SB}{GitHub repo}.}.

\subsection{Evaluation by Stress Dimension}
\label{sec:stress}

\mpara{Structural Noise
($p_{prop}$: $CP_1$, $CP_5$, $CP_6$).}
As $p_{prop}$ increases, properties are progressively removed from the graph (\autoref{fig:f1score}). 
This leads to more patterns, stressing structural heterogeneity ($CP_1$), pattern cardinality ($CP_5$), and edge patterns ($CP_6$).
Micro-F1 remains comparatively stable for approaches that rely on both labels and structure, since majority-based F1 tolerates mixed clusters as long as they are still dominated by the correct type.
AMI and ARI expose the inconsistencies of the groupings, since they penalize if the cluster consists of other types.
It's important to notice that this degradation in AMI also happens in fully labeled datasets for structure-aware methods that rely on patterns, and thus they can mix several different types.
So, this justifies why the F1-score alone is not sufficient to estimate if an approach infers and assigns the schema types correctly.

\mpara{Missing Labels ($p_{label}$: $CP_2$).}
Increasing  $p_{label}$ directly activates $CP_2$ (\autoref{fig:f1score}), distinguishing how much each method depends on labels rather than properties. Methods that rely mainly on labels degrade sharply at $p_{label}=50\%$ and especially when all labels are removed ($p_{label}=100\%$). The LLM-assisted method uses key and value semantics and has the highest node AMI without labels.

\mpara{Multi-Label Effects (datasets, $p^{1}_{label}$: $CP_3$).}
Datasets such as MB6, FIB25, HET.IO, and IYP contain multi-labeled nodes.
HET.IO specifically, attaches a global integration label to every node.
This stress $CP_3$ 
and, in the case of generic integration labels, blur type boundaries in a way reminiscent of $CP_4$. 
In
\autoref{fig:f1score}, these datasets exhibit larger variance across methods. 
Label-driven systems often over-merge instances when integration labels dominate.
When noise is introduced or labels are partially removed, this over-merging effect becomes even more pronounced.

\mpara{Synonymy ($k$, $q$: $CP_4$).}
\autoref{fig:cp4-types} shows the effect of partial synonym replacement for $k \in \{2,4\}$ and $q \in \{25\%,50\%\}$, with uniform and skewed selection. Label-based methods infer more types as different labels are treated as a distinct type. On StarWars, SchemI and Labels-Only increase from 6 to 16 types at $k=2$, $q=25\%$ (skewed), and to 28 at $k=4$, $q=50\%$ (skewed); PG-HIVE infers 10 in both cases. Skew can reduce fragmentation: on MB6, Labels-Only infers 347 types with skewed selection versus 536 with uniform selection at $k=4$, $q=50\%$. \oraclename\ type count remains fixed, while those of Props-Only are unaffected by label replacement.
The LLM method recovers the six StarWars types across these cases, but its behavior varies across datasets: on FIB25 it infers 142 types at $k=4$, $q=50\%$ (skewed), against five in the reference.

\newcommand{\barlegentry}[2]{\raisebox{0.1ex}{\color{#1}\rule{5pt}{5pt}}~#2}
\newcommand{\barlegend}{%
{\centering\sffamily\fontsize{7.5}{9}\selectfont\setlength{\tabcolsep}{3pt}%
\begin{adjustbox}{max width=\linewidth}
\begin{tabular}{lllll}
\barlegentry{colorSchemI}{SchemI} & \barlegentry{colorGMM}{GMMSchema} & \barlegentry{colorELSH}{PG-HIVE} & \barlegentry{colorAllInOne}{All-in-One} & \barlegentry{colorLabelOnly}{Labels-Only} \\
\barlegentry{colorPropOnly}{Props-Only} & \barlegentry{colorHDBSCAN}{HDBSCAN} & \barlegentry{colorKMeans}{K-Means} & \barlegentry{colorLLM}{LLM} & \\
\end{tabular}
\end{adjustbox}\par}
}
\begin{figure}[!t]
\centering
\setlength{\abovecaptionskip}{4pt}%
\input{figures/memory-counts}%
\begin{minipage}[t]{0.39\textwidth}
\vspace{0pt}
{\centering\input{tikzz/connectivity}\par}
\smallskip
{\centering\sffamily\fontsize{7}{10}\selectfont\setlength{\tabcolsep}{2pt}%
\begin{adjustbox}{max width=\linewidth}
\begin{tabular}{lll}
\shortlegentry{styleSchemI}{SchemI} & \shortlegentry{styleLabelOnly}{Labels-Only} & \shortlegentry{styleKMeans}{K-Means} \\
\shortlegentry{styleELSH}{PG-HIVE} & \shortlegentry{stylePropOnly}{Props-Only} & \shortlegentry{styleHDBSCAN}{HDBSCAN} \\
\shortlegentry{styleLLM}{LLM} & \shortlegentry{styleAllInOne}{All-in-One} & \legline{thick, dashed, color=black}{Ground truth} \\
\end{tabular}
\end{adjustbox}\par}
\caption{Number of edge types under connectivity degradation for CP8 (node isolation, $p_{iso}$) and CP9 (edge removal, $p_{edge}$), fully labeled.}
\label{fig:cp89-types}\label{fig:cp89-types-app}
\Description{Panels compare inferred edge type counts with a dashed reference line when zero, one quarter or half of the nodes are isolated (left) or edges are removed (right).}
\end{minipage}\hfill
\begin{minipage}[t]{0.59\textwidth}
\vspace{0pt}
{\centering\begingroup
\newcommand{\execclock}{%
  \tikz[baseline=-0.55ex, line width=0.65pt] {%
    \clip (-3.8pt,-3.8pt) rectangle (3.8pt,3.8pt);
    \draw (0pt,0pt) circle (3.2pt);
    \draw (0pt,0pt) -- (0pt,2pt);
    \draw (0pt,0pt) -- (1.4pt,-0.8pt);
  }%
}
\definecolor{elsh}  {RGB}{255,165,0}
\definecolor{gmm}   {RGB}{160,48,64}
\definecolor{schemi}{RGB}{10,50,188}
\definecolor{colorAllInOne} {RGB}{90,90,90}
\definecolor{colorLabelOnly}{RGB}{220,20,60}
\definecolor{colorPropOnly} {RGB}{170,0,255}
\definecolor{colorHDBSCAN}  {RGB}{0,170,170}
\definecolor{colorKMeans}   {RGB}{0,130,0}

\newcommand{\execplots}[8]{%
  \addplot[fill=schemi, draw=none, bar shift=-6.60pt] coordinates {#1};
  \addplot[fill=gmm, draw=none, bar shift=-4.95pt] coordinates {#2};
  \addplot[fill=elsh, draw=none, bar shift=-3.30pt] coordinates {#3};
  \addplot[fill=colorAllInOne, draw=none, bar shift=-1.65pt] coordinates {#4};
  \addplot[fill=colorLabelOnly, draw=none, bar shift=0.00pt] coordinates {#5};
  \addplot[fill=colorPropOnly, draw=none, bar shift=1.65pt] coordinates {#6};
  \addplot[fill=colorHDBSCAN, draw=none, bar shift=3.30pt] coordinates {#7};
  \addplot[fill=colorKMeans, draw=none, bar shift=4.95pt] coordinates {#8};
}
\begin{tikzpicture}
\begin{groupplot}[
  group style={group size=2 by 5, horizontal sep=19pt, vertical sep=13pt,
    xticklabels at=edge bottom, xlabels at=edge bottom},
  ybar, width=0.385\linewidth, height=37pt, scale only axis, /pgf/bar width=1.5pt,
  symbolic x coords={0,10,20,30,40}, xtick=data, xlabel={$p_{prop}$ (\%)},
  tick label style={font=\sffamily\fontsize{7}{8}\selectfont, inner sep=1.5pt},
  label style={font=\sffamily\fontsize{8}{9}\selectfont, inner sep=1pt},
  ylabel style={at={(axis description cs:0,0.5)}, anchor=base, yshift=19pt, inner sep=0pt},
  title style={font=\sffamily\fontsize{8}{9}\selectfont, yshift=-5pt},
  enlarge x limits=0.12, enlarge y limits={upper=0.08},
  yminorticks=false, axis line style={very thin}, tick style={very thin},
  clip mode=individual, ymode=log, log basis y=10, log origin y=infty
]
\nextgroupplot[title={StarWars}, ymin=0.1, ymax=100, ytick={0.1,1,10,100}, ylabel={Time (s)}]
\execplots
  {(0,0.64)(10,0.60)(20,0.61)(30,0.60)(40,0.60)}
  {(0,1.52)(10,1.87)(20,1.66)(30,1.72)(40,1.80)}
  {(0,9.34)(10,9.15)(20,9.36)(30,9.19)(40,9.20)}
  {(0,0.68)(10,0.67)(20,0.61)(30,0.67)(40,0.60)}
  {(0,0.57)(10,0.61)(20,0.56)(30,0.60)(40,0.56)}
  {(0,0.63)(10,0.58)(20,0.75)(30,0.57)(40,0.64)}
  {(0,1.35)(10,1.36)(20,1.28)(30,1.23)(40,1.29)}
  {(0,1.32)(10,1.28)(20,1.26)(30,1.36)(40,1.22)}
\addplot[fill=colorLLM,draw=none,bar shift=6.60pt] coordinates {(0,4.5645)(10,13.8339)(20,19.1764)(30,20.2588)(40,65.4491)};
\nextgroupplot[title={POLE}, ymin=1, ymax=100]
\execplots
  {(0,7.65)(10,9.41)(20,13.45)(30,14.60)(40,15.32)}
  {(0,5.56)(10,6.20)(20,6.74)(30,6.92)(40,6.32)}
  {(0,12.36)(10,12.47)(20,12.62)(30,12.55)(40,12.43)}
  {(0,5.89)(10,5.89)(20,5.92)(30,5.99)(40,5.98)}
  {(0,6.32)(10,6.29)(20,6.28)(30,6.23)(40,6.18)}
  {(0,6.97)(10,7.13)(20,7.08)(30,6.87)(40,6.67)}
  {(0,7.65)(10,7.81)(20,7.75)(30,7.66)(40,7.76)}
  {(0,7.95)(10,8.15)(20,7.94)(30,7.82)(40,8.16)}
\addplot[fill=colorLLM,draw=none,bar shift=6.60pt] coordinates {(0,25.1021)(10,33.9363)(20,41.1877)(30,44.0158)(40,40.4744)};
\nextgroupplot[title={MB6}, ymin=10, ymax=1000, ylabel={Time (s)}]
\execplots
  {(0,63.35)(10,63.30)(20,62.45)(30,62.81)(40,64.50)}
  {(0,29.54)(10,32.41)(20,35.10)(30,36.98)(40,38.70)}
  {(0,46.30)(10,47.36)(20,46.62)(30,46.77)(40,45.29)}
  {(0,45.78)(10,46.13)(20,46.76)(30,46.60)(40,48.11)}
  {(0,51.23)(10,49.96)(20,50.64)(30,49.90)(40,51.97)}
  {(0,52.17)(10,52.56)(20,52.01)(30,52.22)(40,54.51)}
  {(0,57.25)(10,57.58)(20,58.35)(30,57.35)(40,58.72)}
  {(0,55.99)(10,57.60)(20,56.80)(30,56.87)(40,58.79)}
\addplot[fill=colorLLM,draw=none,bar shift=6.60pt] coordinates {(0,173.7965)(10,254.3135)(20,338.8966)(30,273.5200)(40,243.3375)};
\nextgroupplot[title={HET.IO}, ymin=1, ymax=1000]
\execplots
  {(0,105.30)(10,101.46)(20,100.33)(30,101.99)(40,100.67)}
  {(0,4.70)(10,5.45)(20,5.50)(30,5.59)(40,5.64)}
  {(0,101.53)(10,94.19)(20,92.98)(30,91.40)(40,86.44)}
  {(0,79.19)(10,79.16)(20,80.20)(30,79.81)(40,77.36)}
  {(0,81.09)(10,78.91)(20,80.65)(30,79.40)(40,77.95)}
  {(0,81.49)(10,79.94)(20,81.14)(30,80.90)(40,80.03)}
  {(0,82.16)(10,82.96)(20,82.01)(30,83.03)(40,81.25)}
  {(0,80.61)(10,83.20)(20,80.32)(30,81.43)(40,81.14)}
\addplot[fill=colorLLM,draw=none,bar shift=6.60pt] coordinates {(0,196.8871)(10,205.9295)(20,199.3688)(30,198.4217)(40,212.3887)};
\nextgroupplot[title={FIB25}, ymin=10, ymax=1000, ylabel={Time (s)}]
\execplots
  {(0,107.52)(10,105.68)(20,106.26)(30,106.07)(40,104.57)}
  {(0,46.06)(10,56.93)(20,63.94)(30,67.17)(40,69.95)}
  {(0,75.79)(10,75.22)(20,73.83)(30,75.15)(40,75.05)}
  {(0,78.89)(10,77.71)(20,78.63)(30,77.70)(40,78.71)}
  {(0,84.11)(10,84.64)(20,84.15)(30,84.25)(40,83.11)}
  {(0,87.54)(10,86.74)(20,87.23)(30,86.79)(40,86.73)}
  {(0,94.92)(10,96.41)(20,92.41)(30,93.86)(40,93.20)}
  {(0,92.77)(10,94.22)(20,93.56)(30,95.73)(40,93.42)}
\addplot[fill=colorLLM,draw=none,bar shift=6.60pt] coordinates {(0,267.5592)(10,369.4472)(20,442.3935)(30,617.3013)(40,694.5065)};
\nextgroupplot[title={ICIJ}, ymin=10, ymax=45000]
\execplots
  {(0,253.30)(10,356.06)(20,384.41)(30,446.63)(40,460.69)}
  {(0,170.88)(10,503.57)(20,777.87)(30,1157.64)(40,1857.62)}
  {(0,269.33)(10,246.21)(20,230.71)(30,223.27)(40,205.34)}
  {(0,175.34)(10,174.53)(20,174.58)(30,172.30)(40,169.65)}
  {(0,184.60)(10,183.15)(20,184.32)(30,181.60)(40,185.42)}
  {(0,229.76)(10,227.58)(20,229.20)(30,223.49)(40,222.47)}
  {(0,242.36)(10,884.32)(20,3483.94)(30,6524.00)(40,9430.21)}
  {(0,243.07)(10,248.25)(20,258.60)(30,249.88)(40,256.63)}
\addplot[fill=colorLLM,draw=none,bar shift=6.60pt] coordinates {(0,1029.8298)};
\node[anchor=south, inner sep=0.35pt, xshift=3.5pt, text=colorLLM, fill=white, overlay] at (axis cs:10,10000) {\execclock};
\node[anchor=south, inner sep=0.35pt, xshift=3.5pt, text=colorLLM, fill=white, overlay] at (axis cs:20,10000) {\execclock};
\node[anchor=south, inner sep=0.35pt, xshift=3.5pt, text=colorLLM, fill=white, overlay] at (axis cs:30,10000) {\execclock};
\node[anchor=south, inner sep=0.35pt, xshift=3.5pt, text=colorLLM, fill=white, overlay] at (axis cs:40,10000) {\execclock};
\nextgroupplot[title={Cord19}, ymin=100, ymax=10000, ylabel={Time (s)}]
\execplots
  {(0,482.91)(10,480.39)(20,482.21)(30,483.47)(40,487.39)}
  {(0,338.09)(10,385.52)(20,408.04)(30,416.87)(40,404.42)}
  {(0,402.40)(10,391.57)(20,381.77)(30,378.21)(40,365.84)}
  {(0,355.92)(10,351.09)(20,349.51)(30,350.71)(40,345.70)}
  {(0,375.61)(10,389.57)(20,368.18)(30,375.44)(40,379.21)}
  {(0,426.54)(10,424.88)(20,425.81)(30,418.35)(40,408.82)}
  {(0,454.42)(10,459.97)(20,457.12)(30,455.47)(40,445.89)}
  {(0,467.92)(10,457.08)(20,460.41)(30,442.41)(40,438.36)}
\addplot[fill=colorLLM,draw=none,bar shift=6.60pt] coordinates {(0,1561.1436)(10,1956.6608)(20,1625.6224)(30,1592.6608)(40,1552.2997)};
\nextgroupplot[title={Twitch}, ymin=100, ymax=10000]
\execplots
  {(0,770.97)(10,771.50)(20,765.44)(30,770.10)(40,761.25)}
  {(0,365.70)(10,360.28)(20,369.44)(30,365.44)(40,364.34)}
  {(0,424.49)(10,425.51)(20,423.15)(30,426.58)(40,426.31)}
  {(0,584.64)(10,588.47)(20,581.03)(30,582.35)(40,588.98)}
  {(0,624.01)(10,623.65)(20,611.85)(30,618.18)(40,628.13)}
  {(0,644.06)(10,634.05)(20,637.41)(30,634.86)(40,635.54)}
  {(0,676.64)(10,686.34)(20,676.29)(30,678.44)(40,681.49)}
  {(0,699.93)(10,685.87)(20,678.50)(30,668.66)(40,670.71)}
\addplot[fill=colorLLM,draw=none,bar shift=6.60pt] coordinates {(0,1482.4623)(10,1507.5562)(20,1494.8552)(30,1446.1249)(40,1438.0919)};
\nextgroupplot[title={LDBC}, ymin=100, ymax=10000, ylabel={Time (s)}]
\execplots
  {(0,648.29)(10,656.91)(20,649.91)(30,650.15)(40,650.45)}
  {(0,190.51)(10,238.38)(20,250.56)(30,252.72)(40,251.79)}
  {(0,388.41)(10,376.00)(20,376.26)(30,361.47)(40,352.95)}
  {(0,521.98)(10,522.41)(20,508.60)(30,501.19)(40,511.05)}
  {(0,529.80)(10,537.60)(20,535.34)(30,533.99)(40,529.33)}
  {(0,581.16)(10,560.71)(20,583.12)(30,561.87)(40,567.85)}
  {(0,593.40)(10,583.22)(20,590.05)(30,597.70)(40,592.81)}
  {(0,615.07)(10,592.48)(20,589.63)(30,580.97)(40,579.13)}
\addplot[fill=colorLLM,draw=none,bar shift=6.60pt] coordinates {(0,1784.4059)(10,2079.6948)(20,2855.5579)(30,1861.9426)(40,2263.5059)};
\nextgroupplot[title={IYP}, ymin=100, ymax=100000]
\execplots
  {(0,3505.00)(10,3450.00)(20,3536.00)(30,3789.00)(40,3901.00)}
  {(0,903.40)(10,923.20)(20,1019.70)(30,1228.50)(40,1500.00)}
  {(0,968.80)(10,971.00)(20,961.00)(30,984.00)(40,981.00)}
  {(0,1463.50)(10,1563.50)(20,1663.50)(30,1563.50)(40,1663.50)}
  {(0,1522.00)(10,1626.00)(20,1730.00)(30,1626.00)(40,1730.00)}
  {(0,1895.70)(10,2095.70)(20,2295.70)(30,2395.70)(40,2595.70)}
  {(0,2162.40)(10,3062.40)(20,3862.40)(30,4162.40)(40,5262.40)}
  {(0,2120.40)(10,2120.40)(20,2120.40)(30,2120.40)(40,2120.40)}
\addplot[fill=colorLLM,draw=none,bar shift=6.60pt] coordinates {(0,69204.1285)};
\node[anchor=south, inner sep=0.35pt, xshift=3.5pt, text=colorLLM, fill=white, overlay] at (axis cs:10,10000) {\execclock};
\node[anchor=south, inner sep=0.35pt, xshift=3.5pt, text=colorLLM, fill=white, overlay] at (axis cs:20,10000) {\execclock};
\node[anchor=south, inner sep=0.35pt, xshift=3.5pt, text=colorLLM, fill=white, overlay] at (axis cs:30,10000) {\execclock};
\node[anchor=south, inner sep=0.35pt, xshift=3.5pt, text=colorLLM, fill=white, overlay] at (axis cs:40,10000) {\execclock};
\end{groupplot}
\end{tikzpicture}
\endgroup\par}
\barlegend
\caption{Exec. times per dataset across noise levels 0\%--40\%. \pgsbclock\ indicates a timeout of 24 hours, for the LLM-assisted baseline.}
\label{fig:exec_time}
\Description{Ten bar charts compare running times on a logarithmic scale as noise increases from zero to forty percent. Clock symbols flag timeouts.}
\medskip
{\centering\centering
\definecolor{elsh}{RGB}{255,165,0}
\definecolor{gmm}{RGB}{160,48,64}
\definecolor{schemi}{RGB}{10,50,188}
\definecolor{colorAllInOne}{RGB}{90,90,90}
\definecolor{colorLabelOnly}{RGB}{220,20,60}
\definecolor{colorPropOnly}{RGB}{170,0,255}
\definecolor{colorHDBSCAN}{RGB}{0,170,170}
\definecolor{colorKMeans}{RGB}{0,130,0}
\begin{tikzpicture}
\begin{axis}[
  ybar, width=0.885\linewidth, height=32pt, scale only axis, /pgf/bar width=1.5pt,
  xmin=-0.55, xmax=9.55, xtick={0,1,2,3,4,5,6,7,8,9},
  xticklabels={StarWars,POLE,MB6,HET.IO,FIB25,ICIJ,Cord19,Twitch,LDBC,IYP},
  xticklabel style={font=\sffamily\fontsize{7}{8}\selectfont, inner sep=1pt,rotate=40,anchor=east},
  yticklabel style={font=\sffamily\fontsize{7}{8}\selectfont, inner sep=1.5pt},
  ylabel={Error}, ylabel style={font=\sffamily\fontsize{7}{8}\selectfont, at={(axis description cs:0,0.5)}, anchor=base, yshift=19pt, inner sep=0pt},
  ymin=0, ymax=1, ymajorgrids,
  axis line style={very thin}, tick style={very thin},
  unbounded coords=discard, filter discard warning=false,
]
\addplot[fill=schemi,draw=none,bar shift=-6.60pt]
  table[x=dataset,y=SHEMI_LABELS]{figures/gql-datatype-plot-v1.dat};
\addplot[fill=gmm,draw=none,bar shift=-4.95pt]
  table[x=dataset,y=GMM]{figures/gql-datatype-plot-v1.dat};
\addplot[fill=elsh,draw=none,bar shift=-3.30pt]
  table[x=dataset,y=PG_HIVE_LSH]{figures/gql-datatype-plot-v1.dat};
\addplot[fill=colorAllInOne,draw=none,bar shift=-1.65pt]
  table[x=dataset,y=ALL_IN_ONE]{figures/gql-datatype-plot-v1.dat};
\addplot[fill=colorLabelOnly,draw=none,bar shift=0.00pt]
  table[x=dataset,y=LABELS_ONLY]{figures/gql-datatype-plot-v1.dat};
\addplot[fill=colorPropOnly,draw=none,bar shift=1.65pt]
  table[x=dataset,y=PROPERTIES_ONLY]{figures/gql-datatype-plot-v1.dat};
\addplot[fill=colorHDBSCAN,draw=none,bar shift=3.30pt]
  table[x=dataset,y=HDBSCAN]{figures/gql-datatype-plot-v1.dat};
\addplot[fill=colorKMeans,draw=none,bar shift=4.95pt]
  table[x=dataset,y=KMEANS]{figures/gql-datatype-plot-v1.dat};
\addplot[fill=colorLLM,draw=none,bar shift=6.60pt]
  table[x=dataset,y=LLM]{figures/gql-datatype-plot-v1.dat};
\end{axis}
\end{tikzpicture}\par}
\barlegend
\caption{Datatype error per method and dataset.}
\label{fig:type_error}
\Description{Bar chart of the datatype error of each discovery method on each dataset.}
\medskip
{\centering\begin{tikzpicture}
\begin{axis}[
  width=0.885\linewidth, height=34pt, scale only axis,
  ybar, /pgf/bar width=1.5pt,
  ymode=log, log basis y=2, log origin=infty,
  ymin=0.0625, ymax=450, xmin=-0.55, xmax=9.55,
  xtick={0,1,2,3,4,5,6,7,8,9},
  xticklabels={StarWars,POLE,MB6,HET.IO,FIB25,ICIJ,Cord19,Twitch,LDBC,IYP},
  ytick={0.125,2,32,450}, yticklabels={0.12,2,32,450},
  ylabel={RSS (GiB)},
  x tick label style={font=\sffamily\fontsize{7}{8}\selectfont, inner sep=1pt,rotate=40,anchor=east},
  y tick label style={font=\sffamily\fontsize{7}{8}\selectfont, inner sep=1.5pt},
  label style={font=\tiny},
  ylabel style={font=\sffamily\fontsize{7}{8}\selectfont, at={(axis description cs:0,0.5)}, anchor=base, yshift=19pt, inner sep=0pt},
  ytick pos=left, yticklabel pos=left,
  axis line style={very thin}, tick style={very thin},
  ymajorgrids=true,
  yminorticks=false, minor y tick num=0,
  clip mode=individual,
  unbounded coords=discard, filter discard warning=false,
]
\addplot[fill=colorSchemI,draw=none,bar shift=-6.60pt]
  table[x=dataset,y=SHEMI_LABELS]{figures/memory-plot.dat};
\addplot[fill=colorGMM,draw=none,bar shift=-4.95pt]
  table[x=dataset,y=GMM]{figures/memory-plot.dat};
\addplot[fill=colorELSH,draw=none,bar shift=-3.30pt]
  table[x=dataset,y=PG_HIVE_LSH]{figures/memory-plot.dat};
\addplot[fill=colorAllInOne,draw=none,bar shift=-1.65pt]
  table[x=dataset,y=ALL_IN_ONE]{figures/memory-plot.dat};
\addplot[fill=colorLabelOnly,draw=none,bar shift=0.00pt]
  table[x=dataset,y=LABELS_ONLY]{figures/memory-plot.dat};
\addplot[fill=colorPropOnly,draw=none,bar shift=1.65pt]
  table[x=dataset,y=PROPERTIES_ONLY]{figures/memory-plot.dat};
\addplot[fill=colorHDBSCAN,draw=none,bar shift=3.30pt]
  table[x=dataset,y=HDBSCAN]{figures/memory-plot.dat};
\addplot[fill=colorKMeans,draw=none,bar shift=4.95pt]
  table[x=dataset,y=KMEANS]{figures/memory-plot.dat};
\addplot[fill=colorLLM,draw=none,bar shift=6.60pt]
  table[x=dataset,y=LLM]{figures/memory-plot.dat};
\end{axis}
\end{tikzpicture}\par}
\barlegend
\caption{Peak RSS per method on the original graphs.}
\label{fig:memory}
\Description{Bar chart of the peak resident memory of each discovery method on each dataset, on a logarithmic scale.}
\end{minipage}
\end{figure}

\mpara{Node vs Edge Type Inference ($p_{prop}$, $p_{label}$, $p_{iso}$, $p_{edge}$:} $CP_1$, $CP_2$, $CP_5$, $CP_6$, $CP_8$, $CP_9$).
Node types tend to exhibit higher structural variability (\autoref{tab:datasets_and_cps}) and are more frequently affected by missing labels ($p_{label}=\{50\%,100\%\}$ in \autoref{fig:f1score}). 
As a result, node inference is particularly sensitive to structural heterogeneity ($CP_1$) and missing labels ($CP_2$). 
All systems, except GMMSchema, behave 
differently when they infer the edges compared to node type discovery. 
This happens because edges in PGs always carry a relationship label, while node labels can be fully removed by $p_{label}$. 
As a result, SchemI and the label-based baselines (All-in-One, Labels-Only, Props-Only, HDBSCAN, \oraclename) achieve a near-perfect edge micro-F1 ($\approx 0.986$–$0.987$) at every $p_{prop}$ and $p_{label}$ level, since this signal is never affected.
PG-HIVE's edge micro-F1 is lower even though edge labels are never removed: on fully labelled graphs it is $0.900$ at $p_{prop}=0\%$ and $0.724$ at $40\%$, against $\approx 0.986$ for the baselines. The baselines group edges by relationship type by construction. 
PG-HIVE instead clusters vectors that combine the edge label with its properties and endpoint labels, so edges with different labels but similar vectors can share a cluster. PG-HIVE also selects its parameters adaptively, which may contribute.
However, this stability in edge micro-F1 is misleading based on the AMI and ARI.
Isolating nodes ($p_{iso}$) removes their incident edges, so methods find fewer edge types as fewer endpoint combinations remain; partial edge removal ($p_{edge}$) follows the same trend (\autoref{fig:cp89-types}). Both interventions change $CP_8$ and $CP_9$ together.

\mpara{Partial Edge Removal ($p_{edge}$:} $CP_8$, $CP_9$).
\autoref{fig:cp89-types-app} reports the number of inferred edge types as edges are removed. Removing edges reduces connectivity ($CP_9$) and density ($CP_8$), so fewer endpoint combinations remain observable.
On the original graphs, SchemI infers 17, 9, and 24 edge types on POLE, MB6, and HET.IO, compared with 16, 3, and 16 in the reference.
On StarWars ($10$ vs.\ $4$) and FIB25 ($9$ vs.\ $3$), it also overestimates, although the count decreases as edges are removed. Except on IYP, PG-HIVE reports an almost unchanged number of edge types across all removal levels, but this stability does not indicate accurate recovery.
It underestimates the ground truth on POLE ($6$ vs.\ $16$), HET.IO ($6$ vs.\ $16$), and Cord19 ($8$ vs.\ $16$), while overestimating it on MB6 ($4$ vs.\ $3$) and IYP ($75$ vs.\ $25$).
Its mostly flat curves therefore show limited sensitivity to edge removal.

\mpara{Isolating $CP$s.}
Tables~\ref{tab:isolation}, \ref{tab:isolation-labels}, and~\ref{tab:isolation-edges} split two knobs. In \autoref{tab:isolation}, we remove 20\% and 40\% of the properties from only the nodes ($V$), only the edges ($E$), or both ($V{+}E$), and report node Macro-F1. Node-only removal lowers node scores of key-based methods (HET.IO, 40\%: Props-Only $0.508\rightarrow0.367$, \oraclename\ $1.000\rightarrow0.302$); under edge-only removal, they score $0.508$ and $0.908$, respectively. On ICIJ, Props-Only likewise drops from $0.613$ to $0.555$ under node-only removal but stays at $0.613$ under edge-only removal, while SchemI and Labels-Only remain at $1.000$ in both. PG-HIVE's node score on HET.IO also drops under edge-only removal ($0.584\rightarrow0.386$), suggesting that the adaptive clustering uses edge evidence. On ICIJ, PG-HIVE does not fall below its original score ($0.617$) when properties are removed from only nodes or only edges, but drops to $0.408$ and $0.442$ when both are removed at 20\% and 40\%, respectively. In contrast, HDBSCAN is barely affected in any setting (at least $0.988$ on both datasets). In \autoref{tab:isolation-labels}, we remove one or all labels from 50\% of the multi-label nodes, and report node Macro-F1. Removing one label ($p^{1}_{label}$) costs label-driven methods less than removing all labels (MB6, SchemI: $0.985$ vs.\ $0.532$), so their loss comes mainly from $CP_2$, not $CP_3$. On HET.IO, Labels-Only drops from $0.855$ with one label removed to $0.679$ with all labels removed, while PG-HIVE falls from $0.386$ to $0.298$. Props-Only is unchanged, as it does not use labels. In \autoref{tab:isolation-edges}, we remove 40\% of the properties from only the nodes or only the edges, and report edge Macro-F1. Baseline scores stay at $1.000$ as they group edges by label, whereas PG-HIVE scores $0.659$ and $0.598$ on HET.IO after node-only and edge-only property removal, respectively.

\mpara{Data Type Inference.}
\autoref{fig:type_error} reports the error of the inferred data types. For each property of a ground-truth type and a corresponding inferred type, we compare their data types. An inferred type that cannot represent the observed values costs $1$. Differences between numeric types receive a smaller penalty: each step between integer or floating-point widths costs $0.25$, similarly for signed and unsigned integers the cost is $0.25$. For example, if the ground truth is \texttt{UINT8}, predicting \texttt{UINT16} costs $0.25$, while predicting \texttt{STRING} costs $1$.  
Properties present in only one of the two types are also penalized. Therefore, the error depends on both the inferred data types and how each method groups the instances. For methods that do not infer data types, we assume \texttt{STRING}.

\begin{table}[!t]
\centering
\begin{minipage}[t]{0.54\textwidth}
\centering
\caption{Node macro-F1 for property removal from nodes ($V$), edges ($E$), and both ($V{+}E$).}
\label{tab:isolation}
\footnotesize
\setlength{\tabcolsep}{2pt}
\begin{adjustbox}{max width=\columnwidth}
\begin{tabular}{llrrrrrrr}
\toprule
& & & \multicolumn{3}{c}{20\%} & \multicolumn{3}{c}{40\%} \\
Dataset & Method & Original & $V$ & $E$ & $V{+}E$ & $V$ & $E$ & $V{+}E$ \\
\midrule
HET.IO & SchemI & 1.000 & 1.000 & 1.000 & 1.000 & 1.000 & 1.000 & 1.000  \\
 & GMM & 1.000 & 0.544 & 0.545 & 1.000 & 0.545 & 0.545 & 1.000  \\
 & PG-HIVE & 0.584 & 0.430 & 0.386 & 0.419 & 0.417 & 0.386 & 0.409  \\
 & All-in-One & 0.056 & 0.056 & 0.056 & 0.056 & 0.056 & 0.056 & 0.056  \\
 & Labels-Only & 1.000 & 1.000 & 1.000 & 1.000 & 1.000 & 1.000 & 1.000  \\
 & Props-Only & 0.508 & 0.405 & 0.508 & 0.404 & 0.367 & 0.508 & 0.367  \\
 & HDBSCAN & 1.000 & 1.000 & 1.000 & 1.000 & 1.000 & 1.000 & 1.000  \\
 & K-Means & 1.000 & 0.413 & 0.908 & 0.415 & 0.302 & 0.908 & 0.399  \\
 & LLM & 1.000 & 0.956 & 1.000 & 1.000 & 0.838 & 1.000 & 0.960  \\
\midrule
ICIJ & SchemI & 1.000 & 1.000 & 1.000 & 1.000 & 1.000 & 1.000 & 1.000  \\
 & GMM & 1.000 & 0.993 & 1.000 & 0.999 & 0.996 & 1.000 & 1.000  \\
 & PG-HIVE & 0.617 & 0.668 & 0.621 & 0.408 & 0.644 & 0.621 & 0.442  \\
 & All-in-One & 0.096 & 0.096 & 0.096 & 0.096 & 0.096 & 0.096 & 0.096  \\
 & Labels-Only & 1.000 & 1.000 & 1.000 & 1.000 & 1.000 & 1.000 & 1.000  \\
 & Props-Only & 0.613 & 0.591 & 0.613 & 0.603 & 0.555 & 0.613 & 0.582  \\
 & HDBSCAN & 1.000 & 0.999 & 1.000 & 1.000 & 0.994 & 1.000 & 0.988  \\
 & K-Means & 0.297 & 0.296 & 0.297 & 0.296 & 0.228 & 0.297 & 0.274  \\
 & LLM & 0.833 & \pgsbclock & 0.751 & \pgsbclock & \pgsbclock & 0.751 & \pgsbclock  \\
\bottomrule
\end{tabular}\end{adjustbox}

\par\medskip
\centering
\caption{Node AMI under the nominal reference (P3) and the structural reference (P4), on original graphs and with full label removal and 20\% property removal.}
\label{tab:casestudy}
\scriptsize
\setlength{\tabcolsep}{4pt}
\begin{adjustbox}{max width=\linewidth}
\begin{tabular}{l|rrrr|rrrr}
\toprule
 & \multicolumn{4}{c|}{\textbf{ICIJ}} & \multicolumn{4}{c}{\textbf{HET.IO}} \\
 & \multicolumn{2}{c}{Original} & \multicolumn{2}{c|}{Perturbed} & \multicolumn{2}{c}{Original} & \multicolumn{2}{c}{Perturbed} \\
\textbf{Method} & Nom. & Struct. & Nom. & Struct. & Nom. & Struct. & Nom. & Struct. \\
\midrule
SchemI & 1.00 & 0.54 & 0.00 & 0.00 & 1.00 & 0.99 & 0.00 & 0.00 \\
GMMSchema & 0.56 & 0.98 & 0.24 & 0.37 & 0.96 & 1.00 & 0.27 & 0.28 \\
PG-HIVE & 0.73 & 0.74 & 0.22 & 0.47 & 0.74 & 0.75 & 0.30 & 0.30 \\
Labels-Only & 1.00 & 0.54 & 0.00 & 0.00 & 1.00 & 0.99 & 0.00 & 0.00 \\
Props-Only & 0.52 & 0.99 & 0.22 & 0.47 & 0.76 & 0.77 & 0.30 & 0.30 \\
HDBSCAN & 0.54 & 1.00 & 0.22 & 0.47 & 1.00 & 0.99 & 0.30 & 0.30 \\
K-Means & 0.56 & 0.59 & 0.23 & 0.47 & 0.99 & 0.99 & 0.33 & 0.33 \\
LLM-assisted & 1.00 & 0.54 & \pgsbclock & \pgsbclock & 1.00 & 0.99 & 0.52 & 0.52 \\
\bottomrule
\end{tabular}
\end{adjustbox}

\end{minipage}\hfill
\begin{minipage}[t]{0.44\textwidth}
\centering
\caption{Node macro-F1 after removing one label or all labels from 50\% of multi-label nodes.}
\label{tab:isolation-labels}
\scriptsize
\setlength{\tabcolsep}{3pt}
\begin{adjustbox}{max width=\linewidth}
\begin{tabular}{lrrrr}
\toprule
 & \multicolumn{2}{c}{MB6} & \multicolumn{2}{c}{HET.IO} \\
Method & One & All & One & All \\
\midrule
SchemI & 0.985 & 0.532 & 0.855 & 0.670 \\
GMM & 0.796 & 0.662 & 0.705 & 0.554 \\
PG-HIVE & 0.986 & 0.710 & 0.386 & 0.298 \\
All-in-One & 0.158 & 0.158 & 0.056 & 0.056 \\
Labels-Only & 0.985 & 0.575 & 0.855 & 0.679 \\
Props-Only & 0.987 & 0.987 & 0.508 & 0.508 \\
HDBSCAN & 0.958 & 0.695 & 0.921 & 0.830 \\
K-Means & 0.556 & 0.718 & 0.490 & 0.514 \\
LLM & 0.694 & 0.783 & 0.913 & 0.830 \\
\bottomrule
\end{tabular}
\end{adjustbox}

\par\medskip
\centering
\caption{Edge macro-F1 after removing 40\% of properties from nodes ($V$) or edges ($E$).}
\label{tab:isolation-edges}
\scriptsize
\setlength{\tabcolsep}{3pt}
\begin{adjustbox}{max width=\linewidth}
\begin{tabular}{lrrrr}
\toprule
 & \multicolumn{2}{c}{HET.IO} & \multicolumn{2}{c}{ICIJ} \\
Method & $V$ & $E$ & $V$ & $E$ \\
\midrule
SchemI & 1.000 & 1.000 & 1.000 & 1.000 \\
GMM & -- & -- & -- & -- \\
PG-HIVE & 0.659 & 0.598 & 0.348 & 0.541 \\
All-in-One & 1.000 & 1.000 & 1.000 & 1.000 \\
Labels-Only & 1.000 & 1.000 & 1.000 & 1.000 \\
Props-Only & 1.000 & 1.000 & 1.000 & 1.000 \\
HDBSCAN & 1.000 & 1.000 & 1.000 & 1.000 \\
K-Means & 1.000 & 1.000 & 1.000 & 1.000 \\
LLM & 1.000 & 1.000 & \pgsbclock & 1.000 \\
\bottomrule
\end{tabular}
\end{adjustbox}

\par\medskip
\centering
\captionsetup*{type=table}
\caption{Mean Norm. ED (\%) for profiles P0--P4.}
\label{tab:target-profiles}
\begingroup
\scriptsize
\setlength{\tabcolsep}{1.1pt}
\renewcommand{\arraystretch}{0.93}
\newcommand{\profilepending}{\textcolor{gray}{\texttt{TBD}}}
\begin{adjustbox}{max width=\linewidth}
\begin{tabular}{lccccc}
\toprule
\textbf{Method} & \textbf{P0} & \textbf{P1} & \textbf{P2} & \textbf{P3} & \textbf{P4} \\
\midrule
SchemI & 32.8 & 22.7 & 26.3 & 35.2 & \underline{51.9} \\
GMMSchema & 62.3 & 76.4 & 82.8 & 86.6 & 89.0 \\
PG-HIVE & \underline{26.1} & \underline{20.5} & \underline{19.5} & \underline{19.6} & 61.1 \\
All-in-One & 48.4 & 69.0 & 77.9 & 83.0 & 89.4 \\
Labels-Only & 28.9 & 50.6 & 62.7 & 70.2 & 77.0 \\
Props-Only & 72.0 & 80.0 & 84.2 & 87.0 & 63.5 \\
HDBSCAN & 42.8 & 61.4 & 71.1 & 77.0 & 73.6 \\
K-Means & 43.1 & 59.7 & 69.0 & 74.9 & 73.5 \\
LLM-assisted & 36.9 & 24.1 & 26.5 & 25.8 & 56.0 \\
\bottomrule
\end{tabular}
\end{adjustbox}
\endgroup

\end{minipage}
\par\bigskip
\begin{minipage}[t]{0.54\textwidth}
\vspace{0pt}
\centering
\captionsetup{type=figure}
\begin{tikzpicture}
\begin{loglogaxis}[
  width=0.87\linewidth, height=42pt, scale only axis,
  xlabel={LDBC scale factor}, ylabel={Time (s)},
  xmin=0.9, xmax=34, xtick={1,3,10,30}, xticklabels={1,3,10,30},
  minor tick style={draw=none}, log basis y=10,
  tick label style={font=\sffamily\fontsize{7}{8}\selectfont, inner sep=1.5pt},
  label style={font=\sffamily\fontsize{7.5}{8}\selectfont, inner sep=1pt},
]
\addplot[styleGMM, mark size=1.3pt] coordinates {(1,45)(3,75)(10,152)(30,420)};
\addplot[styleSchemI, mark size=1.3pt] coordinates {(1,150)(3,800)(10,4301)(30,20437)};
\addplot[styleELSH, mark size=1.3pt] coordinates {(1,80)(3,130)(10,384)(30,1320)};
\addplot[styleAllInOne, mark size=1.3pt] coordinates {(1,515)(3,2053)(10,6753)(30,20378)};
\addplot[styleLabelOnly, mark size=1.3pt] coordinates {(1,524)(3,2088)(10,6869)(30,20728)};
\addplot[stylePropOnly, mark size=1.3pt] coordinates {(1,582)(3,2319)(10,7629)(30,23021)};
\addplot[styleHDBSCAN, mark size=1.3pt] coordinates {(1,557)(3,962)(10,1849)(30,5286)};
\addplot[styleKMeans, mark size=1.3pt] coordinates {(1,601)(3,1002)(10,2030)(30,5608)};
\end{loglogaxis}
\end{tikzpicture}\par
{\centering\sffamily\fontsize{6.5}{8}\selectfont\setlength{\tabcolsep}{3pt}%
\begin{adjustbox}{max width=\linewidth}
\begin{tabular}{llll}
\shortlegentry{styleSchemI}{SchemI} & \shortlegentry{styleELSH}{PG-HIVE} & \shortlegentry{styleLabelOnly}{Labels-Only} & \shortlegentry{styleHDBSCAN}{HDBSCAN} \\
\shortlegentry{styleGMM}{GMMSchema} & \shortlegentry{styleAllInOne}{All-in-One} & \shortlegentry{stylePropOnly}{Props-Only} & \shortlegentry{styleKMeans}{K-Means} \\
\end{tabular}
\end{adjustbox}\par}
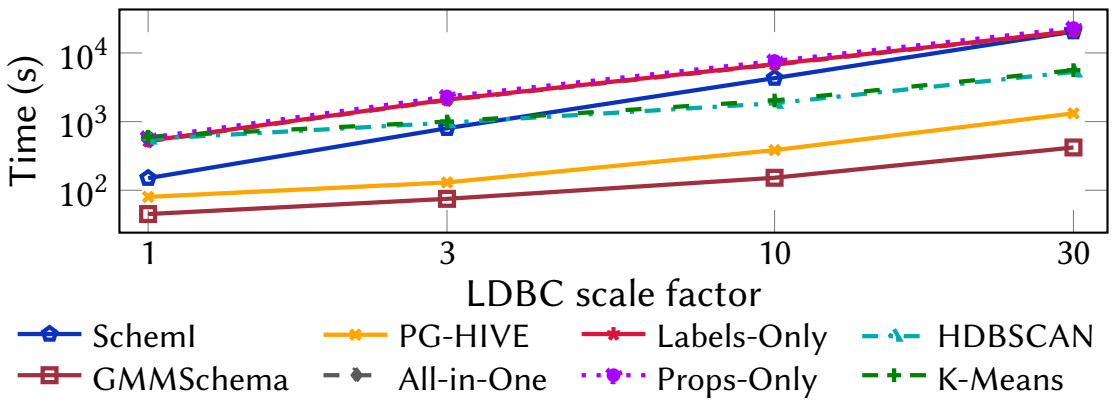
\caption{Exec. time across LDBC factors.}
\label{fig:scalability-runtimes}
\Description{Line chart of execution time against LDBC scale factors 1, 3, 10 and 30 on logarithmic axes for eight methods.}
\end{minipage}\hfill
\begin{minipage}[t]{0.44\textwidth}
\vspace{0pt}
\centering
\captionsetup{type=table}
\caption{LDBC scale factor statistics ($CP_7$).}
\label{tab:scale-factors}
\scriptsize
\renewcommand{\arraystretch}{1.0}
\setlength{\tabcolsep}{3pt}
\begin{tabular*}{0.78\linewidth}{@{\extracolsep{\fill}}lccc@{}}
\toprule
Scale factor & Nodes & Edges & Dump Size \\
\midrule
LDBC-1  & 3.18 M   & 17.26 M  & 451 MB \\
LDBC-3  & 11.4 M   & 70 M     & 4.7 GB \\
LDBC-10 & 36.5 M   & 231.3 M  & 16 GB \\
LDBC-30 & 106.7 M  & 701.4 M  & 47 GB \\
\bottomrule
\end{tabular*}

\end{minipage}%

\end{table}
\mpara{Efficiency and Scalability ($p_{prop}$, scale factor:} $CP_7$).
\autoref{fig:exec_time} reports execution time across datasets as property noise increases from 0\% to 40\%. Generally, runtime is driven more by the size of the dataset than by noise. While higher noise slightly increases the cost of clustering, it remains modest compared to scale.
SchemI and the LLM baseline are consistently the slowest methods across most datasets, with runtime increasing on large graphs such as ICIJ, Cord19, and IYP. The LLM baseline requires more time as noise increases, because noise creates more patterns which leads to more API calls and token usage. The LLM baseline exceeded the 24 hour timeout in ICIJ and IYP after injecting noise (10-40\%).
GMMSchema is the fastest method on datasets with a simple structure, it is sensitive to noise
in heterogeneous graphs. 
For example, on ICIJ, its runtime rises from 171\,s at 0\% noise to 1{,}858\,s at 40\% noise (about $11\times$). HDBSCAN shows a similar increase.
PG-HIVE exhibits stable, near-linear scaling behavior, with execution time remaining relatively unaffected by increasing noise, indicating that clustering is less sensitive to missing properties.
\oraclename\ behaves similarly.
The rest of the baselines (All-in-One, Labels-Only, Props-Only) are mostly affected by the size of the graph, rather than by noise or the number of patterns. In \autoref{fig:memory} we report peak memory. PG-HIVE uses more memory than all approaches on all graphs, while GMM remains the lowest at scale. The LLM baseline has the lowest memory footprint, as Gemini is an external service.
To test scalability with respect to the graph size, we use the LDBC scale factors~\cite{angles2020ldbc} (\autoref{tab:scale-factors}, \autoref{fig:scalability-runtimes}), which show
that execution time increases 
 with dataset size. From scale factor 1 to 30, SchemI shows super-linear growth ($\approx 136\times$), while All-in-One, Labels-Only and Props-Only grow roughly linearly ($\approx 40\times$).
 GMMSchema scales more smoothly ($\approx 9\times$) and remains relatively fast across scale factors, as it applies sampling during clustering, reducing the input size. 
Overall, graph size ($CP_7$) is the primary determinant of runtime, but structural complexity can also have an effect.
This becomes visible on datasets such as ICIJ and IYP, where the runtimes of GMMSchema and HDBSCAN increase as property removal creates additional patterns.
Thus, increasing graph size alone is not sufficient to examine scalability for schema discovery, because runtime may also depend on the number and distribution of patterns induced by an evolving schema.

\mpara{Sensitivity to the reference.}\label{sec:sensitivity}
Under P0--P3, PG-HIVE has the lowest mean edit-distance across all datasets (26.1, 20.5, 19.5, 19.6\%; \autoref{tab:target-profiles}). Under P4, SchemI (51.9\%) and the LLM-assisted method (56.0\%) have lower edit-distance than PG-HIVE (61.1\%).
On MB6, FIB25, Cord19 and ICIJ, which have many patterns per type, Props-Only or HDBSCAN has the lowest P4 distance. Method ranking therefore also depends on the typing reference.

\mpara{Validity of the reference on real datasets.} \autoref{tab:casestudy} scores the same outputs against the nominal reference and a structural reference with one type per pattern. We report node AMI on the original graphs and with all labels and 20\% of properties removed. In HET.IO, the integration label occurs in every label set, so it does not change the nominal reference; nominal and structural scores differ by at most $0.04$. In ICIJ, 6 node types cover 208 patterns; for example, nodes with the \texttt{Entity} label have 143 distinct property patterns. The ranking on the original graph reverses: Labels-Only, SchemI and the LLM-assisted baseline drop from $1.00$ to $0.54$, while Props-Only, HDBSCAN and GMMSchema rise to $0.98$--$1.00$. Clean-data scores on real datasets thus measure agreement with the source labelling. Under label removal, label-driven methods score $0.00$ against both references, so the perturbed-setting conclusions hold under either reference.

\newcommand{\legendbox}[1]{%
  \begingroup
  \setlength{\fboxsep}{0pt}%
  \colorbox{#1}{\phantom{\rule{4mm}{2.5mm}}}%
  \endgroup
}
\definecolor{softgreen}{RGB}{146,208,80}
\definecolor{softyellow}{RGB}{255,217,102}
\definecolor{softred}{RGB}{224,102,102}
\begin{figure}[!h]
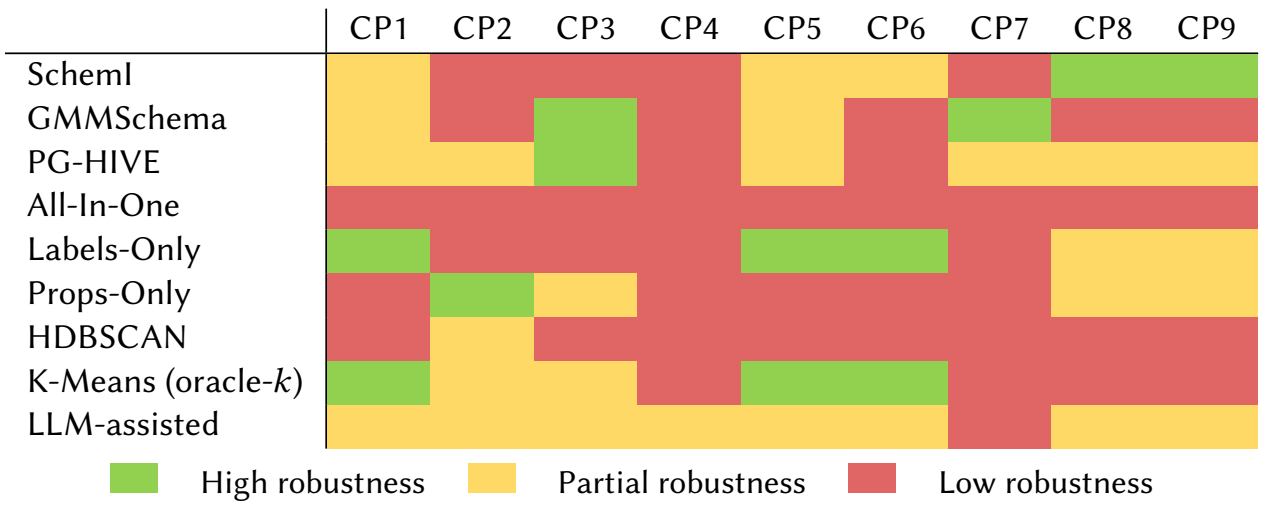

\sffamily
\footnotesize
\centering
\resizebox{0.6\columnwidth}{!}{%
\begin{tabular}{l|ccccccccc}
 & CP1 & CP2 & CP3 & CP4 & CP5  & CP6 & CP7 & CP8 & CP9\\
\hline
SchemI & \cellcolor{softyellow} & \cellcolor{softred} & \cellcolor{softred} & \cellcolor{softred} & \cellcolor{softyellow} & \cellcolor{softyellow} & \cellcolor{softred} & \cellcolor{softgreen}& \cellcolor{softgreen} \\
GMMSchema & \cellcolor{softyellow} & \cellcolor{softred} & \cellcolor{softgreen} & \cellcolor{softred} & \cellcolor{softyellow}  & \cellcolor{softred} & \cellcolor{softgreen} & \cellcolor{softred}& \cellcolor{softred}\\
PG-HIVE & \cellcolor{softyellow} & \cellcolor{softyellow} & \cellcolor{softgreen} & \cellcolor{softred} & \cellcolor{softyellow}  & \cellcolor{softred} & \cellcolor{softyellow} &\cellcolor{softyellow}& \cellcolor{softyellow} \\
All-In-One & \cellcolor{softred}  & \cellcolor{softred}  & \cellcolor{softred}  & \cellcolor{softred}  &  \cellcolor{softred} &  \cellcolor{softred} & \cellcolor{softred}  & \cellcolor{softred} & \cellcolor{softred} \\
Labels-Only & \cellcolor{softgreen} & \cellcolor{softred}  & \cellcolor{softred}  & \cellcolor{softred}   & \cellcolor{softgreen} &  \cellcolor{softgreen} & \cellcolor{softred} & \cellcolor{softyellow} & \cellcolor{softyellow} \\
Props-Only & \cellcolor{softred} & \cellcolor{softgreen} &  \cellcolor{softyellow} & \cellcolor{softred}   & \cellcolor{softred} & \cellcolor{softred} & \cellcolor{softred}   & \cellcolor{softyellow} & \cellcolor{softyellow} \\
HDBSCAN & \cellcolor{softred} & \cellcolor{softyellow} & \cellcolor{softred} & \cellcolor{softred}  & \cellcolor{softred} & \cellcolor{softred} &\cellcolor{softred} & \cellcolor{softred} & \cellcolor{softred}   \\
{\oraclename} & \cellcolor{softgreen} & \cellcolor{softyellow} & \cellcolor{softyellow} & \cellcolor{softred}  & \cellcolor{softgreen} & \cellcolor{softgreen} &\cellcolor{softred}  & \cellcolor{softred} &\cellcolor{softred}  \\
LLM-assisted & \cellcolor{softyellow} & \cellcolor{softyellow}
& \cellcolor{softyellow}
& \cellcolor{softyellow}
& \cellcolor{softyellow}
& \cellcolor{softyellow}
& \cellcolor{softred}
& \cellcolor{softyellow}
& \cellcolor{softyellow}  \\
\end{tabular}
}

\par\smallskip
\resizebox{0.5\columnwidth}{!}{%

\begin{tabular}{@{}llllll@{}}
\legendbox{softgreen} & High robustness  &
\legendbox{softyellow} & Partial robustness &
\legendbox{softred} & Low robustness
\end{tabular}
}
\caption{Qualitative robustness across choke points.
}
\label{fig:heatmap}
\Description{A matrix compares the robustness of discovery methods across nine choke points. The cell colors encode the qualitative assessments in the legend.}
\end{figure}

\subsection{Evaluation Insights}
\label{sec:insights}

\autoref{fig:heatmap} shows how each system behaves across the $CP$s. Green denotes robust performance, yellow moderate sensitivity, and red vulnerability.
SchemI while performing great at coherent datasets, is vulnerable to label removal, synonymy, multi-label datasets and scale.
GMMSchema scales the best across methods, but shows moderate sensitivity across the structural choke points. 
It struggles under complete label absence ($CP_2$) and synonymy ($CP_4$), indicating that still relies on labeling signals; its sampling-based design, however, keeps efficiency stable.
PG-HIVE is stable under property and label removal, on multi-label datasets and at scale, but struggles to infer edges.
 
\mpara{Behavior and trends.}
Across all stress conditions, a clear distinction emerges between label-driven and structure-aware methods. On fully labeled datasets their performance is comparable, but the differences appear as label availability decreases: label-driven methods (GMMSchema, SchemI, Labels-Only) gradually lose accuracy as $p_{label}$ increases, and degrade sharply when labels are removed entirely ($CP_2$), and create too many types under synonymy ($CP_4$), treating different names for the same concept as distinct types. PG-HIVE remains relatively stable under $CP_1$--$CP_3$ and $CP_7$. However, it is less accurate on coherent datasets and generally struggles to infer edge types. This captures one of the main findings of PG-SB: there is no universally best method, and the most appropriate choice depends on the quality and characteristics of the input data.
These findings qualify, rather than contradict, the
conclusions of earlier evaluations. 
The near-perfect accuracy
originally reported for label-driven
approaches{~\cite{lbath2021schema,DBLP:conf/edbt/BonifatiDM22,DBLP:journals/pvldb/BonifatiDMGJLP22}}
is faithfully reproduced by PG-SB on clean, fully labeled inputs; what
changes is the scope of validity of those results, since the favorable
conditions under which they were obtained rarely hold in real scenarios. 
Additionally, achieving $0\%$ data-type inference error requires examining all instances.
 
\mpara{Unexpected findings.}
A high F1 score does not necessarily imply an accurate inferred schema. 
F1 evaluates whether instances are assigned to groups of similar items but, a method may achieve high F1 while omitting properties, assigning incorrect data types, or misclassifying optionality and cardinalities. This is exposed by the edit-distance and data-type results, which capture schema-level errors.
Similarly, F1 can remain high even when AMI and ARI decrease substantially. 
For instance, when several ground-truth types are merged into one cluster dominated by a single type
(e.g., over 95\% of Twitch nodes are assigned to type ``User'').
Moreover, robustness in node-type discovery does not translate to edge-type discovery: structure-aware methods such as PG-HIVE combine the relationship label with edge properties that $p_{prop}$ removes, instead of partitioning by the always-available label, so label-based methods reach an edge micro-F1 of ${\approx}0.986$ that AMI and ARI reveal to be an overstatement of the clustering quality.
This observation also revisits an established evaluation practice. Prior studies, including those introducing the systems, relied on accuracy or F1 as the primary, and often sole, quality indicator. Our results suggest that this practice, while entirely reasonable, can unintentionally overstate schema quality, and that instance-level metrics should be complemented by AMI/ARI and schema-level measures.
 
\mpara{Recommendations.}
Methods should be selected according to the target dataset's properties rather than a single overall ranking. On curated graphs label-driven methods are a natural choice. For curated datasets, GMMSchema is accurate and scales well thanks to its sampling strategy (\autoref{sec:stress}).
When labels are sparse or inconsistent, as is often the case in real-world data, PG-HIVE represents a more robust option under reduced label availability, although its performance still leaves room for improvement. Synonymy, finally, remains an open limitation: label-dependent methods create a separate type per synonym, and only the LLM-assisted baseline reconciles some variants (\autoref{fig:cp4-types}). This holds already under partial injection ($q=25\%$), which is closer to vocabulary drift than complete injection.
These findings complement rather than contradict prior evaluations: each system performs best under particular dataset conditions, while our evaluation clarifies where these advantages hold and where they break down.

\mpara{Interpretability and error correction.}
Label-driven methods (SchemI, GMMSchema, Labels-Only) are directly interpretable: each type corresponds to a label set, so an incorrect type can be traced through its labels. 
Clustering-based methods (PG-HIVE, HDBSCAN, \oraclename) are harder to explain, as a group depends on features, similarity thresholds, and parameters.
PG-SB supports diagnosis at the level of conditions rather than individual method results: the choke points indicate \emph{why} a method fails (e.g., missing labels or synonymy), guiding users toward a method suited to their data. 
Explaining individual assignments, correcting them, and preventing recurring errors require interface support and a user study, which we leave to future work.

\mpara{LLM-assisted discovery.}
The LLM-assisted method remains robust when labels are missing or replaced by synonyms (Fig.~\ref{fig:f1score}, Fig.~\ref{fig:cp4-types}, Table~\ref{tab:casestudy}). 
On original graphs, it follows the source labels like the label-driven methods: on ICIJ, its node AMI drops from $1.00$ under the nominal reference to $0.54$ under the structural one (Table~\ref{tab:casestudy}). 
Its cost grows with the number of node patterns ($CP_5$). For example, removing 10\% of the properties raises its input tokens from 8.2K to 116.8K on StarWars. Because of this cost, most ICIJ and IYP results are unavailable (\pgsbclock\ in \autoref{tab:casestudy} and \autoref{tab:isolation}).
Finally, its scores may benefit from prior knowledge of public schemas (e.g., StarWars, POLE, LDBC)
and, under synonymy, from the injected synonyms being generated by the same model.

\section{Conclusions}
\label{sec:conclusion}

We introduced PG-SB, the first benchmark dedicated to schema discovery for PGs. It combines a benchmark-oriented specification of the task (target language, validity conditions, and reference convention), ten heterogeneous real and synthetic datasets with systematically constructed reference schemas, a configurable perturbation framework, and assignment-level, schema-level, and efficiency metrics.
By linking failures to dataset-level indicators and knobs, PG-SB serves as both a comparison platform and a diagnostic tool, showing that none of the evaluated configurations remains robust across structural heterogeneity, missing labels, and synonymy simultaneously. 
These limitations point to concrete future directions: improving synonym reconciliation ($CP_4$), by combining clustering with more specified LLM-based reconciliation (e.g., through ontologies); strengthening edge-type inference through connectivity signals (e.g., node neighborhoods), elevating schema-level similarity via the edit-distance measure, and to target more reference types from other GQL features, each with its own reference construction, validity conditions, and edit operations.
Beyond these, PG-SB can be extended to test schema evolution~\cite{hausler2026heterogeneity}, transformation~\cite{bonifati2024transforming}, 
and structural features such as path constraints~\cite{dumbrava2026expressive}.

\begin{acks}
The work reported in this paper was partially supported by DataGEMS (Grant Agreement 101188416), MULTIPULM (Grant Agreement No 101226783), CLIMAID (Grant Agreement No 101344755) and AIRIS (Grant Agreement No 101289094) EU projects funded by the European Union's Horizon Europe Research and Innovation programme.
We thank Azedine Mani, Head of the IT team (UFR Mathématiques et Informatique, Université Paris Cité), for his pivotal role in creating and making available computational resources essential to this work.
\end{acks}

\bibliographystyle{ACM-Reference-Format}
\bibliography{bibliography}

\end{document}